\pdfoutput=1

\documentclass[camera,letterpaper,nomarginnotes,nonarrowgutter]{jpaper}

\PassOptionsToPackage{hyphens}{url}
\usepackage[bookmarks=true,breaklinks=true,colorlinks,linkcolor=black,citecolor=black,urlcolor=blue]{hyperref}
\usepackage{amsmath,amssymb}
\usepackage[noadjust]{cite}
\usepackage{balance}
\usepackage{fancyhdr}
\usepackage{array}
\usepackage{stfloats}
\usepackage{enumitem}

\usepackage{graphicx}
\usepackage{textcomp}
\usepackage{xcolor}
\usepackage{microtype}
\usepackage{url}
\usepackage{booktabs}
\usepackage{multirow,booktabs,siunitx,graphicx}
\usepackage{tabularx}
\usepackage{subcaption}

\usepackage{tikz}
\usetikzlibrary{patterns, arrows.meta, positioning, shapes.geometric}

\usepackage[acronym,nonumberlist,nowarn]{glossaries}
\glsdisablehyper
\newacronym{ADI}{ADI}{Alternating Direction Implicit}
\newacronym{AGU}{AGU}{Address Generation Unit}
\newacronym[longplural={Access History Tables}]{AHT}{AHT}{Access History Table}
\newacronym{AHT-R}{AHT-R}{Access History Table - Read}
\newacronym{AHT-W}{AHT-W}{Access History Table - Write-Back}
\newacronym{AIP}{AIP}{Access Interval Predictor}
\newacronym{TPOT}{TPOT}{time per output token}
\newacronym{SLO}{SLO}{service-level objective}
\newacronym{POP}{POP}{preemptible opportunistic prefetching}

\newacronym{AL}{AL}{Added Latency for column accesses}
\newacronym{ASIC}{ASIC}{Application Specific Integrated Circuit}
\newacronym{AVX}{AVX}{Advanced Vector Extensions}
\newacronym{FP8}{FP8}{8-bit floating-point}
\newacronym{FP4}{FP4}{4-bit floating-point}
\newacronym{BF16}{BF16}{16-bit brain floating-point}
\newacronym[longplural={Basic Block Vectors}]{BBV}{BBV}{Basic Block Vector}
\newacronym{BHT}{BHT}{Branch History Table}
\newacronym{ECC}{ECC}{error correction code}
\newacronym{MABM}{MABM}{mat-aware bit mapping}
\newacronym{HBM}{HBM}{high bandwidth memory}
\newacronym{SLC}{SLC}{single-level cell}
\newacronym{GPU}{GPU}{graphics processing unit}
\newacronym{CTA}{CTA}{cooperative thread array}
\newacronym{TPU}{TPU}{tensor processing unit}
\newacronym{NPU}{NPU}{neural processing unit}
\newacronym{HBF}{HBF}{high bandwidth flash}
\newacronym{D2D}{D2D}{die-to-die}
\newacronym{CBA}{CBA}{CMOS directly bonded to array}

\newacronym{DDR4}{DDR4}{Double-Data Rate 4}
\newacronym{MIMD}{MIMD}{multiple-instruction multiple-data}
\newacronym{SIMT}{SIMT}{Single Instruction Multiple Threads}
\newacronym{SLP}{SALP}{subarray-level parallelism}
\newacronym{BLP}{BLP}{bank-level parallelism}
\newacronym{LLM}{LLM}{large language model}

\newacronym{NN}{NN}{neural network}
\newacronym{BTB}{BTB}{Branch Target Buffer}
\newacronym{CAS}{CAS}{Column Address Strobe}
\newacronym{AMAT}{AMAT}{Average Memory Access Time}
\newacronym{CCD}{CCD}{Column to Column Delay}
\newacronym{AI}{AI}{Arithmetic Intensity}
\newacronym[longplural={Columnar Database Systems}]{CDBS}{CDBS}{Columnar Database System}
\newacronym[longplural={Chip Multiprocessors}]{CMP}{CMP}{Chip Multiprocessor}
\newacronym{CMT}{CMT}{Chip Multithreading}
\newacronym[longplural={Coarse-Grain Reconfigurable Arrays}]{CGRA}{CGRA}{Coarse-Grain Reconfigurable Array}
\newacronym{C-RAM}{C-RAM}{Computational-RAM}
\newacronym{CWD}{CWD}{Column Write Delay}
\newacronym{DBI}{DBI}{Dynamic Binary Instrumentation}
\newacronym[longplural={Database Management Systems}]{DBMS}{DBMS}{Database Management System}
\newacronym{DDR}{DDR}{Double Data Rate}
\newacronym{DEWP}{DEWP}{Dead Line and Early Write-Back Predictor}
\newacronym{DRAM}{DRAM}{dynamic random access memory}
\newacronym{DSBP}{DSBP}{Dead Sub-Block Predictor}
\newacronym{DSM}{DSM}{Decomposed Storage Manage}
\newacronym{FAW}{FAW}{Four row Activation Window}
\newacronym{FP}{FP}{Floating-Point}
\newacronym{EDP}{EDP}{Energy-Delay Product}
\newacronym{FCFS}{FCFS}{First-Come First-Serve}
\newacronym{FIFO}{FIFO}{first-in first-out}
\newacronym{FSM}{FSM}{finite state machine}
\newacronym{FPGA}{FPGA}{Field-Programmable Gate Array}
\newacronym[longplural={Functional Units}]{FU}{FU}{Functional Unit}
\newacronym{GAg}{GAg}{Global Adaptive branch prediction using one Global PHT}
\newacronym{GAs}{GAs}{Global Adaptive branch prediction using per-Set PHT}
\newacronym{GCC}{GCC}{GNU Compiler Collection}
\newacronym{GEMS}{GEMS}{General Execution-driven Multiprocessor Simulator}
\newacronym[longplural={General Purpose Processors}]{GPP}{GPP}{General Purpose Processor}
\newacronym{HMC}{HMC}{Hybrid Memory Cube}
\newacronym{HIVE}{HIVE}{HMC Instruction Vector Extensions}
\newacronym{IATAC}{IATAC}{Inter-Access Time per Access Count}
\newacronym{ILP}{ILP}{Instruction Level Parallelism}
\newacronym{IPC}{IPC}{Instructions per Cycle}
\newacronym{ISA}{ISA}{Instruction Set Architecture}
\newacronym{IRAM}{IRAM}{Intelligent RAM}
\newacronym{KIPS}{KIPS}{Kilo Instructions per Second}
\newacronym{LDS}{LDS}{Linked Data Structure}
\newacronym{LFSR}{LFSR}{Linear Feedback Shift Register}
\newacronym{LFMR}{LFMR}{Last-to-First Miss-Ratio}
\newacronym{MLP}{MLP}{Memory-Level Parallelism}

\newacronym{LLC}{LLC}{last-level cache}
\newacronym{LRU}{LRU}{least recently used}
\newacronym{LSU}{LSU}{Load Store Unit}
\newacronym{LTP}{LTP}{Last-Touch Predictor}
\newacronym{LvP}{LvP}{Live-time Predictor}
\newacronym{LWP}{LWP}{Last Write Predictor}
\newacronym{MARSS}{MARSS}{Micro Architectural and System Simulator}
\newacronym{McPAT}{McPAT}{Multi-core Power, Area, and Timing}
\newacronym{MIPS}{MIPS}{Microprocessor without Interlocked Pipeline Stages}
\newacronym{MOB}{MOB}{Memory Order Buffer}
\newacronym{MMU}{MMU}{memory management unit}
\newacronym{PuD}{PUD}{processing-using-DRAM}
\newacronym{MPKI}{MPKI}{Misses per Kilo-Instruction}
\newacronym{MSHR}{MSHR}{Miss-Status Handling Registers}
\newacronym{NAS}{NAS}{Numerical Aerodynamic Simulation}
\newacronym{NDP}{NDP}{Near-Data Processing}
\newacronym{NMP}{NMP}{Near Memory Processor}
\newacronym{NoC}{NoC}{Network-on-Chip}
\newacronym{NPB}{NPB}{NAS Parallel Benchmark}
\newacronym{NUCA}{NUCA}{Non-Uniform Cache Architecture}
\newacronym{NUMA}{NUMA}{Non-Uniform Memory Access}
\newacronym{OoO}{OoO}{Out-of-Order}
\newacronym{OpenMP}{OpenMP}{Open Multi-Processing}
\newacronym{OS}{OS}{Operating System}
\newacronym{PAg}{PAg}{Per-address Adaptive branch prediction using one Global PHT}
\newacronym{PAs}{PAs}{Per-address Adaptive branch prediction using per-Set PHT}
\newacronym{PC}{PC}{Program Counter}
\newacronym[longplural={Pointer-Chasing Engines}]{PCE}{PCE}{Pointer-Chasing Engine}
\newacronym{PCM}{PCM}{Performance Counter Monitor}
\newacronym{PIM}{PIM}{processing-in-memory}
\newacronym{FTL}{FTL}{flash translation layer}
\newacronym{SSD}{SSD}{solid-state drive}
\newacronym{MoE}{MoE}{mixture-of-experts}

\newacronym[longplural={Pattern History Tables}]{PHT}{PHT}{Pattern History Table}
\newacronym{RAPL}{RAPL}{Running Average Power Limit}
\newacronym{RAS}{RAS}{Row Address Strobe}
\newacronym{RAT}{RAT}{Registers Alias Table}
\newacronym{RC}{RC}{Row Cycle}
\newacronym{RCD}{RCD}{RAS to CAS Delay}
\newacronym[longplural={Row-based Database Systems}]{RDBS}{RDBS}{Row-based Database System}
\newacronym{ROB}{ROB}{Reorder Buffer}
\newacronym{RRD}{RRD}{Row to Row activation Delay}
\newacronym{DNN}{DNN}{deep neural network}
\newacronym{ANN}{ANN}{Artificial Neural Network}
\newacronym{PnM}{PNM}{processing-near-memory}
\newacronym{PuM}{PUM}{processing-using-memory}
\newacronym{FFD}{FFD}{first-fit-decreasing}
\newacronym{HFF}{HFF}{helper flip-flop}
\newacronym{OBPS}{OBPS}{one-bit per-subarray}
\newacronym{ABOS}{ABOS}{all-bits in one-subarray}
\newacronym{ABPS}{APBS}{all-bits per-subarray}
\newacronym{GEMV}{GEMV}{general matrix-vector product}

\newacronym{RBR}{RBR}{redundant binary representation}
\newacronym{RP}{RP}{Row Precharge}
\newacronym{RTL}{RTL}{Register Transfer Level}
\newacronym{RTP}{RTP}{Read To Precharge}
\newacronym{RVU}{RVU}{Reconfigurable Vector Unit}
\newacronym{SDP}{SDP}{Skewed Dead-Block Predictor}
\newacronym{SESC}{SESC}{Superescalar Simulator}
\newacronym{SSE}{SSE}{Streaming SIMD Extensions}
\newacronym{SFP}{SFP}{Spatial Footprint Predictor}
\newacronym{SiNUCA}{SiNUCA}{Simulator of Non-Uniform Cache Architectures}
\newacronym{SMT}{SMT}{Simultaneous Multi-Threading}
\newacronym{SIMD}{SIMD}{single-instruction multiple-data}
\newacronym{LUT}{LUT}{lookup table}
\newacronym{SM}{SM}{streaming multiprocessor}
\newacronym{LHB}{LHB}{latency-hiding buffer}

\newacronym{SPEC}{SPEC}{Standard Performance Evaluation Corporation}
\newacronym{SoC}{SoC}{System-on-Chip}
\newacronym{SPP}{SPP}{Spatial Pattern Predictor}
\newglossaryentry{SRAM}{type=\acronymtype,name={SRAM},text={SRAM},first={SRAM},plural={SRAMs},firstplural={SRAMs},description={static random access memory}}
\newacronym{SSOR}{SSOR}{Symmetric Successive Over-Relaxation}
\newacronym{SSV}{SSV}{Search Set Vector}
\newacronym{TLB}{TLB}{Translation Look-aside Buffer}
\newacronym{TLP}{TLP}{Thread Level Parallelism}
\newacronym[longplural={through-silicon vias}]{TSV}{TSV}{through-silicon via}
\newacronym{VWQ}{VWQ}{Virtual Write Queue}
\newacronym{WTR}{WTR}{Write Recovery time}
\newacronym{WR}{WR}{Write To Read delay time}
\newacronym{TRA}{TRA}{triple row activation}

\usepackage{xspace}
\usepackage[binary-units=true,per-mode=symbol]{siunitx}

\usepackage{cleveref}
\crefformat{section}{\S#2#1#3}
\crefformat{subsection}{\S#2#1#3}
\crefformat{subsubsection}{\S#2#1#3}
\crefrangeformat{section}{\S\S#3#1#4--#5#2#6}
\crefmultiformat{section}{\S\S#2#1#3}{ and~#2#1#3}{, #2#1#3}{, and~#2#1#3}
\crefrangemultiformat{section}{\S\S#3#1#4--#5#2#6}{ and~#3#1#4--#5#2#6}{, #3#1#4--#5#2#6}{, and~#3#1#4--#5#2#6}
\crefrangeformat{subsection}{\S\S#3#1#4--#5#2#6}
\crefmultiformat{subsection}{\S\S#2#1#3}{ and~#2#1#3}{, #2#1#3}{, and~#2#1#3}
\crefrangemultiformat{subsection}{\S\S#3#1#4--#5#2#6}{ and~#3#1#4--#5#2#6}{, #3#1#4--#5#2#6}{, and~#3#1#4--#5#2#6}
\crefrangeformat{subsubsection}{\S\S#3#1#4--#5#2#6}
\crefmultiformat{subsubsection}{\S\S#2#1#3}{ and~#2#1#3}{, #2#1#3}{, and~#2#1#3}
\crefrangemultiformat{subsubsection}{\S\S#3#1#4--#5#2#6}{ and~#3#1#4--#5#2#6}{, #3#1#4--#5#2#6}{, and~#3#1#4--#5#2#6}

\newcommand{\paratitle}[1]{\vspace{4pt}\noindent\textbf{#1.}}

\newcommand{\li}{(\textit{i})}
\newcommand{\lii}{(\textit{ii})}
\newcommand{\liii}{(\textit{iii})}
\newcommand{\liv}{(\textit{iv})}

\DeclareSIUnit{\billion}{B}
\DeclareSIUnit{\trillion}{T}

\newcommand{\prop}{PACER\xspace}
\newcommand{\propLong}{\underline{P}refetching \underline{A}nd \underline{C}aching of \underline{E}xperts under \underline{R}ead disturb\xspace}
\newcommand{\flint}{FLINT\xspace}
\newcommand{\hthree}{H$^3$\xspace}

\newcommand{\circled}[1]{\tikz[baseline=(char.base)]{\node[shape=circle,draw,inner sep=0pt,fill=black, text=white] (char) {#1};}}
\newcommand{\lcircled}[1]{\tikz[baseline=(char.base)]{\node[shape=circle,draw={rgb,255:red,118;green,113;blue,113},inner sep=0pt,fill={rgb,255:red,118;green,113;blue,113},text=white] (char) {\vphantom{8}\textit{#1}};}}

\usetikzlibrary{fit,calc,decorations.pathreplacing,backgrounds}
\usepackage{tgheros}

\fancypagestyle{cameraready}{%
  \fancyhf{}%
  \fancyfoot[C]{\thepage}%
}
\makeatletter
\def\bstctlcite{\@ifnextchar[{\@bstctlcite}{\@bstctlcite[@auxout]}}
\def\@bstctlcite[#1]#2{\@bsphack
  \@for\@citeb:=#2\do{%
    \edef\@citeb{\expandafter\@firstofone\@citeb}%
    \if@filesw\immediate\write\csname #1\endcsname{\string\citation{\@citeb}}\fi}%
  \@esphack}
\makeatother

\begin{document}
\bstctlcite{IEEEexample:BSTcontrol}

\title{\prop: Accelerating Mixture-of-Experts LLM Inference\\on High Bandwidth Flash Memory\\via Resource-Aware Expert Prefetching and Caching}

\author{
\scalebox{0.9}{Geraldo F. Oliveira$^\dagger$}~\quad
\scalebox{0.9}{Ahmet Caner Yüzügüler$^\dagger$}~\quad
\scalebox{0.9}{Renzo Andri$^\dagger$}~\quad
\scalebox{0.9}{Arash Tavakkol$^\dagger$}\\
\scalebox{0.9}{Mohammad Sadrosadati$^\dagger$}~\quad
\scalebox{0.9}{Onur Mutlu$^\ddagger$}~\quad
\scalebox{0.9}{Lukas Cavigelli$^\dagger$}\vspace{10pt}
\\
\scalebox{0.9}{$^\dagger$~\emph{Huawei Technologies Switzerland AG}} \qquad
\scalebox{0.9}{$^\ddagger$~\emph{ETH Zürich}}
\vspace{5pt}
}

\maketitle
\thispagestyle{cameraready}

\begin{abstract}
The weights of frontier \gls{MoE} \glspl{LLM} exceed the on-package memory capacity of modern accelerators.
\Gls{HBF} addresses this capacity gap by stacking NAND flash dies in the form factor of \gls{HBM}.
However, the \emph{sparse} and \emph{dynamic} expert selection of \gls{MoE} models limits the performance of a demand-driven \gls{HBF} controller.
One possible solution is to prefetch experts ahead of time, as \gls{MoE} offloading systems do.
However, naively enabling such prefetching on an \gls{HBF}-equipped inference accelerator leads to three limitations: \li~\gls{HBF} reads prefetched experts from flash \emph{twice} because demand reads from the inference accelerator overwrite them, \lii~expert weights written to \gls{HBM} compete with the KV cache for \gls{HBM} capacity and with KV cache reads and other demand requests from the inference accelerator for \gls{HBM} bandwidth, and \liii~useless prefetches lead to flash wear.

Our \textbf{goal} is to increase the decode throughput of \gls{MoE} \gls{LLM} inference on an \gls{HBF}-equipped inference accelerator by efficiently prefetching experts from \gls{HBF} into \gls{HBM}.
To this end, we propose \prop (\propLong).
The \emph{key idea} of \prop is to make expert prefetching resource-aware, so that a prefetch uses only the \gls{HBM} bandwidth that the inference accelerator leaves idle, the \gls{HBM} capacity that the KV cache does not occupy, and the flash reads that storing experts in \gls{HBM} saves.
\prop leverages this key idea in software and in hardware. In software, the \prop runtime manages an \gls{HBM} expert cache with a \emph{hint-protected replacement policy}, which protects prefetched experts from eviction until the expert kernels of their layer finish.
In hardware, the \prop controller comprises \li~a \emph{copy-preserving read unit}, which serves demand reads from prefetched experts instead of reading these experts from \gls{HBF}, \lii~an \emph{\gls{HBM} write throttling engine}, which throttles the \gls{HBM} writes of prefetched experts, and \liii~a \emph{lifetime control engine}, which limits the flash reads of useless prefetches to the flash reads that storing experts in \gls{HBM} saves.

Our evaluation on five frontier \gls{MoE} models shows that \prop \li~improves decode throughput by 1.46$\times$ and 3.56$\times$ (on average) over \flint, a state-of-the-art demand-driven \gls{HBF} controller, and \hthree, a prior \gls{HBM}+\gls{HBF} design, respectively, \lii~meets a \SI{50}{\milli\second} \gls{TPOT} \gls{SLO} with 4$\times$ to 6$\times$ fewer inference accelerator packages than an \gls{HBM}-only system at the same batch size, and \liii~extends flash lifetime, in tokens served, by 3.54$\times$ over \flint{}.
\end{abstract}

\glsresetall

\section{Introduction}
\label{sec:intro}

The progress of \glspl{LLM}~\cite{vaswani2017attention,brown2020language,achiam2023gpt4,dubey2024llama3,kaplan2020scaling,deepseekai2026deepseekv4,liu2024deepseek} is increasingly shaped by a widening mismatch between model size and accelerator memory capacity~\cite{gholami2024airadar,sevilla2022compute,pope2023efficiently,kwon2023efficient}.
Frontier \gls{MoE} models~\cite{liu2024deepseek,deepseekai2026deepseekv4,yang2025qwen3,meta2025llama,team2025kimi} exemplify this mismatch, with hundreds of billions to more than a trillion parameters (e.g., 671 billion for DeepSeek-V3~\cite{liu2024deepseek} and one trillion for Kimi K2~\cite{team2025kimi}).
Their weights exceed the on-package memory capacity of modern accelerators, e.g., \SI{192}{\giga\byte} of \gls{HBM} for a B200 \gls{GPU} package~\cite{nvidia2025b200}.
Consequently, deploying these models often requires partitioning them across multiple \gls{GPU} packages~\cite{shoeybi2019megatron,huang2019gpipe,fedus2022switch,lepikhin2020gshard,pope2023efficiently}, increasing deployment cost and introducing interconnect-induced bottlenecks~\cite{aminabadi2022deepspeed,yu2022orca,pope2023efficiently}.
To address this issue, memory vendors~\cite{sandisk2025hbf,ha2026h3} and recent academic proposals~\cite{suh2026hbfworkload,kim2026hbfroadmap,hsu2026haven,sun2025lincoln,wu2026memexplorer} have explored emerging memory technologies as a near-accelerator capacity tier.
A prominent example is \gls{HBF}~\cite{sandisk2025hbf,sandisk2025hbffactsheet,ha2026h3,suh2026hbfworkload,kim2026hbfroadmap,son2026exploring,oliveira2026flintcal,oliveira2026flintarxiv,flint2027hpca,kyung2026kvhbf,park2026cbd,flashaccel2026}, which stacks NAND flash dies in the form factor of \gls{HBM}~\cite{kim2014hbm,jedec2022hbm3,lee2016simultaneous}.
Each \gls{HBF} stack provides hundreds of gigabytes of capacity (e.g., \SI{512}{\giga\byte} for first-generation \gls{HBF}~\cite{sandisk2025hbffactsheet}) at a peak read bandwidth comparable to that of an \gls{HBM} stack (e.g., \SI{1.6}{\tera\byte\per\second}~\cite{sandisk2025hbffactsheet}).
To provide such memory bandwidth from an inherently slow memory medium, \gls{HBF} proposals stream many multi-plane reads, called \emph{bursts}~\cite{flint2027hpca}, across the flash dies of each \gls{HBF} stack.
They coordinate the bursts either with static prefetching of weights for dense models~\cite{ha2026h3} or, for \gls{MoE} models, with demand-driven \gls{HBF} controllers, such as \flint~\cite{flint2027hpca}, which read an expert from flash only when the \gls{GPU} issues a read for it (i.e., a \emph{demand read}).
However, the \emph{sparse} and \emph{dynamic} expert selection of \gls{MoE} models limits the performance of a demand-driven \gls{HBF} controller, because the \gls{GPU} issues the demand read of an expert only after the gate of its layer selects it.

One possible solution is to prefetch experts ahead of time, as \gls{MoE} offloading systems do~\cite{xue2024moeinfinity,li2023lina,kong2024swapmoe,fang2025klotski,yi2025edgemoe,kong2025pcmoe,finemoe2026,patterns2026isca,liu2026step,mu2026domoe,kim2026adept,zhang2026saem,choi2026slicemoe,han2026migmoe,du2024sida,song2024promoe,zhou2025floe,he2026expertflow,wang2027specter,yu2026layerscope,zhao2026mobile,zheng2026ssmoe,wang2026casmoe,li2026commitmoe,director2026,hwang2024pregated,cai2024readme,eliseev2023mixtraloffload,zhang2025daop,fang2025fate,zhong2024adapmoe,tang2024hobbit,zhong2025hybrimoe}.
These systems prefetch experts from host memory or off-chip storage into an \emph{expert cache} in \gls{GPU} memory~\cite{eliseev2023mixtraloffload,zhang2025daop,fang2025fate,zhong2024adapmoe,tang2024hobbit,zhong2025hybrimoe}.
However, naively enabling such prefetching on an \gls{HBF}-equipped \gls{GPU} package leads to three limitations (\cref{sec:motivation}).
First, \gls{HBF} reads prefetched experts from flash twice because demand reads from the \gls{GPU} overwrite them in the \gls{HBF} internal buffer (i.e., page buffer).
A prefetched burst waits in the page buffer until it streams into \gls{HBM}. A demand read that reaches the same page buffer before then overwrites the burst with its own data.
Second, expert weights written to \gls{HBM} compete with the KV cache for \gls{HBM} capacity and with demand requests from the \gls{GPU} (e.g., KV cache reads) for \gls{HBM} bandwidth.
The \gls{HBM} capacity left for the expert cache in \gls{HBM} shrinks as the KV cache grows with the batch size and the context length.
A prefetch also writes its expert into the shared \gls{HBM} stacks, where these \gls{HBM} writes contend with demand requests.
Third, prefetches whose copies the \gls{GPU} never reads from the \gls{HBM} expert cache, called \emph{useless prefetches}, lead to flash wear.
Unlike a useless prefetch from volatile memories, which costs only memory bandwidth and capacity~\cite{mutlu2004cache,srinath2007fdp}, a useless prefetch from \gls{HBF} also disturbs the flash blocks that it reads.

Our \emph{goal} is to increase the decode throughput of \gls{MoE} models on an \gls{HBF}-equipped \gls{GPU} package by efficiently prefetching experts from \gls{HBF} into \gls{HBM}.
To this end, we propose \prop (\propLong), a hardware/software co-designed mechanism that prefetches and caches \gls{MoE} experts from \gls{HBF}.
The \emph{key idea} of \prop is to make expert prefetching resource-aware, so that a prefetch uses only the \gls{HBM} bandwidth that the \gls{GPU} leaves idle, the \gls{HBM} capacity that the KV cache does \emph{not} occupy, and the flash reads that storing experts in \gls{HBM} saves. \prop leverages this key idea in software and in hardware.
In software, the \emph{\prop runtime} predicts the experts of the next \gls{MoE} layer with gate-based prefetching~\cite{eliseev2023mixtraloffload,zhang2025daop,fang2025fate,zhong2024adapmoe,tang2024hobbit,zhong2025hybrimoe} via a \emph{two-stage prefetch} (\cref{sec:background:predict}), which predicts the experts of layer $L{+}1$ once while layer $L$ still computes and again when layer $L{+}1$ starts.
The \prop runtime manages the \gls{HBM} expert cache with the \emph{hint-protected replacement policy}, which protects the experts that the two-stage prefetcher predicts from eviction and evicts the least frequently accessed unprotected expert first.
Every prefetched expert also stays in the \gls{HBM} expert cache until the expert kernels of its layer finish, which mitigates the thrashing of the \gls{HBM} expert cache.
In hardware, the \emph{\prop controller} on the \gls{HBM} and \gls{HBF} base dies issues prefetch requests alongside demand reads and comprises three mechanisms.
First, the \emph{copy-preserving read unit} looks up each demand read in the \gls{HBM} expert cache, and it serves the demand read from the prefetched copy of its burst, holds it until that copy is written into \gls{HBM}, or forwards it to the \gls{HBF} stack of its burst.
Second, the \emph{\gls{HBM} write throttling engine} keeps \gls{HBM} writes from delaying demand requests by limiting them to the \gls{HBM} bandwidth that demand requests leave available.
Third, the \emph{lifetime control engine} keeps \prop from wearing flash faster than a demand-driven \gls{HBF} controller, by limiting the flash reads of its useless prefetches on each \gls{HBF} stack to the flash reads that storing experts in \gls{HBM} saves on that \gls{HBF} stack.

We evaluate \prop on five frontier \gls{MoE} models (DeepSeek-V3~\cite{liu2024deepseek}, DeepSeek-V4-Pro~\cite{deepseekai2026deepseekv4}, Qwen3-235B-A22B~\cite{yang2025qwen3}, Llama-4 Maverick~\cite{meta2025llama}, and Kimi~K2~\cite{team2025kimi}).
We compare \prop against three baselines: \li~\flint~\cite{flint2027hpca}, a demand-driven \gls{HBF} controller, \lii~\hthree~\cite{ha2026h3}, a prior \gls{HBM}+\gls{HBF} design that relies on an \gls{HBM}-side staging buffer and layer-ahead prefetch hints from the deep learning framework, and \liii~\emph{\gls{HBM}-only min-fit}, a multi-\gls{GPU} system that shards the model across the fewest \gls{GPU} packages that hold its weights in aggregate \gls{HBM}.
Our results show that \prop \li~improves decode throughput by 1.46$\times$ and 3.56$\times$ on average (up to 2.71$\times$ and 7.97$\times$) over \flint and \hthree, respectively, \lii~reaches, on average, 98.9\% of the decode throughput of \prop with a perfect predictor, \liii~meets a \SI{50}{\milli\second} \gls{TPOT} \gls{SLO} at up to 4$\times$ the batch size of \flint, with 4$\times$ to 6$\times$ fewer \gls{GPU} packages than \gls{HBM}-only min-fit at the same batch size, and \liv~extends flash lifetime, in tokens served, by 3.54$\times$ on average over \flint{}, and spends, on average, 54.8\% of the energy per token of \flint{}.

We make the following key contributions:
\begin{itemize}[noitemsep,topsep=0pt,parsep=0pt,partopsep=0pt,labelindent=0pt,itemindent=0pt,leftmargin=*]

  \item We identify three limitations of naively enabling expert prefetching of \gls{MoE} offloading systems on an \gls{HBF}-equipped \gls{GPU} package, and we characterize them on five frontier \gls{MoE} models. 
  
  \item We propose \prop, a hardware/software co-designed mechanism that makes expert prefetching from \gls{HBF} resource-aware. To our knowledge, \prop is the \emph{first} mechanism that prefetches dynamically selected \gls{MoE} experts from \gls{HBF} before the gate selects them, without letting demand reads overwrite them, taking \gls{HBM} capacity away from the KV cache, or wearing flash faster than a demand-driven \gls{HBF} controller. 
  
  \item We extensively evaluate \prop on five frontier \gls{MoE} models against \flint, \hthree, and \gls{HBM}-only min-fit, and show that \prop improves decode throughput by 1.46$\times$ and 3.56$\times$ on average over \flint and \hthree, respectively, and extends flash lifetime, in tokens served, by 3.54$\times$ on average over \flint{}.
\end{itemize}

\section{Background}
\label{sec:background}

\subsection{\gls{MoE} Inference and Expert Prefetching}
\label{sec:background:moeprefetch}

\begin{figure}[ht]
  \centering
  \includegraphics[width=\columnwidth]{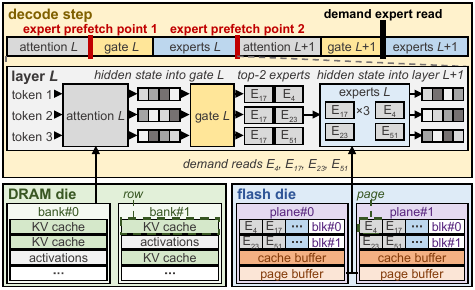}
  \caption{One decode step of an \gls{MoE} model, layer $L$ for three tokens, and where the operands live.}
  \label{fig:decode}
\end{figure}

\paratitle{\gls{MoE} Decode}
\label{sec:background:moe}
\gls{LLM} inference has two phases~\cite{patel2024splitwise,zhong2024distserve,agrawal2024sarathi,pope2023efficiently,zhou2024survey,yu2022orca,kwon2023efficient}.
The \emph{prefill} phase processes all input tokens in parallel to generate the first output token.
The decode phase then generates the remaining output tokens one \emph{decode step} at a time.
A decode step produces one token for every sequence of the batch and runs all layers of the model in order.
Each token carries a vector, its \emph{hidden state}, from one layer to the next.
An \gls{MoE} layer~\cite{lepikhin2020gshard,fedus2022switch,jiang2024mixtral,liu2024deepseek,meta2025llama,team2025kimi} replaces the feed-forward network of a dense layer with many smaller feed-forward networks, called \emph{experts}, and routes each token to only a few of them, its \emph{routed experts}.
As Fig.~\ref{fig:decode} (top) shows for layer $L$, an \gls{MoE} layer runs in three steps.
First, the attention kernels read the KV cache from the DRAM dies of \gls{HBM} and update the hidden state of each token.
Second, the \emph{gate} (also called the router) scores the hidden state of each token against every expert of the layer and selects the $k$ experts with the highest scores.
Third, the \emph{expert kernels} read the weights of the selected experts from memory (e.g., on-package \gls{HBM} or \gls{HBF}, or off-package memory) and add their weighted outputs to the hidden state of each token.

\paratitle{\gls{MoE} Expert Prefetching}
\label{sec:background:predict}
Since the weights of frontier \gls{MoE} models exceed the memory capacity of a \gls{GPU}, \gls{MoE} offloading systems~\cite{eliseev2023mixtraloffload,xue2024moeinfinity,hwang2024pregated,song2024promoe,tang2024hobbit,zhong2024adapmoe,liu2026earth,li2025diffmoe,chen2026firmmoe,lin2026moebalance,zhang2026smoeipdps,li2026weaver,han2026predmoe,chen2026libre,huang2024towardmoe,kim2024monde,kamahori2025fiddler,cao2025moelightning,chen2025ktransformers,wang2025d2moe,angelopoulos2025layeredpaging,skliar2025cacheconditional,ssdoffloading2025harmful,liang2026notall,zhu2026smoe,doucet2026harmoeny,yuan2026moelens,huang2026cpugpu,pan2026trimoe,luo2026lightmoe,chen2026slimcaching} keep expert weights in host memory, storage, or other \glspl{GPU}.
However, the experts of layer $L{+}1$ are known only when the gate of layer $L{+}1$ finishes, right before the expert kernels need their weights, which exposes the latency of fetching them from non-local memory.
Therefore, prior works~\cite{xue2024moeinfinity,li2023lina,kong2024swapmoe,fang2025klotski,yi2025edgemoe,kong2025pcmoe,finemoe2026,patterns2026isca,liu2026step,mu2026domoe,kim2026adept,zhang2026saem,choi2026slicemoe,han2026migmoe,du2024sida,song2024promoe,zhou2025floe,he2026expertflow,wang2027specter,yu2026layerscope,zhao2026mobile,zheng2026ssmoe,wang2026casmoe,li2026commitmoe,director2026,hwang2024pregated,cai2024readme,eliseev2023mixtraloffload,zhang2025daop,fang2025fate,zhong2024adapmoe,tang2024hobbit,zhong2025hybrimoe} predict the experts of upcoming layers ahead of time, using four expert prefetching approaches, which predict from \li~the history of expert selections~\cite{xue2024moeinfinity,li2023lina,kong2024swapmoe,fang2025klotski,yi2025edgemoe,kong2025pcmoe,finemoe2026,patterns2026isca,mu2026domoe,kim2026adept,zhang2026saem,choi2026slicemoe,han2026migmoe}, \lii~a learned or draft model~\cite{du2024sida,song2024promoe,zhou2025floe,he2026expertflow,wang2027specter,yu2026layerscope,zhao2026mobile,zheng2026ssmoe,wang2026casmoe,li2026commitmoe,director2026}, \liii~a model changed to select experts one layer early~\cite{hwang2024pregated,cai2024readme}, or \liv~the unmodified gate of layer $L{+}1$, applied to an earlier hidden state of the token~\cite{eliseev2023mixtraloffload,zhang2025daop,fang2025fate,zhong2024adapmoe,tang2024hobbit,zhong2025hybrimoe}.
In this work, we adopt the last approach, called \emph{gate-based prefetching}, since it needs neither a trained predictor nor a change to the model.
The gate of layer $L{+}1$ selects most of the same experts from an earlier hidden state (e.g., 84\% of them for Mixtral~\cite{zhang2025daop}).

Fig.~\ref{fig:decode} illustrates how gate-based prefetching works.
A gate-based predictor can predict the experts of layer $L{+}1$ at two \emph{expert prefetch points}, which the top of Fig.~\ref{fig:decode} marks.
First, \emph{expert prefetch point~1}, at the start of the gate of layer $L$, applies the gate of layer $L{+}1$ to the \emph{hidden state into gate $L$}.
Its prediction has a \emph{lead time} of about one layer before the expert kernels of layer $L{+}1$ read their weights.
Second, \emph{expert prefetch point~2}, at the start of layer $L{+}1$, applies the same gate to the \emph{hidden state into layer $L{+}1$}.
Its prediction is more accurate, because this hidden state already includes the output of the expert kernels of layer $L$, but its lead time covers only the attention kernels of layer $L{+}1$.
\emph{Two-stage prefetch} uses both expert prefetch points.
Its \emph{first-stage prediction}, at expert prefetch point~1, issues the prefetches early.
Its \emph{second-stage prediction}, at expert prefetch point~2, drops every prefetch that has not yet been issued and whose expert it no longer predicts, and it also issues a prefetch for every expert it predicts that is neither in the \gls{HBM} expert cache nor being prefetched.
For each token, the \emph{prefetch candidates} of a prediction are the $k$ experts that the gate of layer $L{+}1$ scores highest.
The prediction gives each expert that it scores a calibrated \emph{prefetch confidence}, the probability that the gate of layer $L{+}1$ selects that expert for that token.

\subsection{The \gls{HBF}-Equipped \gls{GPU} Package}
\label{sec:background:hbf}

\paratitle{Organization}
\label{sec:background:package}
Recent \gls{HBF} proposals of memory vendors and academic works~\cite{sandisk2025hbf,ha2026h3,suh2026hbfworkload,kim2026hbfroadmap,son2026exploring} integrate NAND flash memory~\cite{bez2003introduction} into a \gls{GPU} package, where a \gls{GPU} die, \gls{HBM} stacks~\cite{jedec2022hbm3,kim2014hbm}, and \gls{HBF} stacks~\cite{sandisk2025hbf,sandisk2025hbffactsheet,ha2026h3,suh2026hbfworkload,kim2026hbfroadmap,son2026exploring,oliveira2026flintcal,oliveira2026flintarxiv,flint2027hpca,kyung2026kvhbf,park2026cbd,flashaccel2026} share a silicon interposer.
An \gls{HBF} stack contains multiple (e.g., 16) flash dies, stacked over an \gls{HBF} base die that holds the flash controller~\cite{suh2026hbfworkload,ha2026h3,son2026exploring}.
Each \gls{HBF} stack serves reads over its own channels~\cite{nadig2023venice,tavakkol2018mqsim,dirik2009performance,tavakkol2014design,eshghi2018ssd,hu2013exploring,cho2015design,gao2014exploiting,gao2018exploiting,tavakkol2016performance,kim2022networked,lee2022mqsim,jung2014sprinkler,chen2011essential}, called \emph{\gls{HBF} channels}.
It provides \SIrange{512}{1024}{\giga\byte} of capacity at a peak read bandwidth comparable to that of an \gls{HBM} stack~\cite{sandisk2025hbf,ha2026h3} (e.g., \SI{1.6}{\tera\byte\per\second} for first-generation \gls{HBF} and more than \SI{2}{\tera\byte\per\second} for second-generation \gls{HBF}~\cite{sandisk2025hbffactsheet}).
The \gls{GPU} reaches \gls{HBF} through the \gls{HBM} base die over a \gls{D2D} link~\cite{sharma2024universal}.
Each flash die integrates tens (e.g., 32) of planes~\cite{kim2026hbfroadmap,suh2026hbfworkload}.
Each plane has hundreds of blocks and two buffers, the page buffer and the cache buffer~\cite{cai2017nand,cai2018reliability,micheloni2010inside,micheloni2018inside,kim20221tb,cho2022tb,kouchi2021128gb,yuh2022tb,kim2023high}.
A \emph{page read} senses one page (e.g., \SI{4}{\kibi\byte}) of one plane into its page buffer in \SIrange{1}{2}{\micro\second}~\cite{suh2026hbfworkload,sandisk2025hbf,shiozawa2020emerging,cheong2018flash}.
A multi-plane read senses one page in each of several planes in parallel~\cite{cai2018reliability,mansouri2022genstore,micheloni2010inside,cho2024aero,park2022flash,hu2011performance,hu2013exploring,jung2014sprinkler,chen2011essential,mao2018improving}.

\paratitle{\gls{HBF}-Driven \gls{LLM} Inference}
\label{sec:background:exec}
Current \gls{HBF} proposals~\cite{ha2026h3,suh2026hbfworkload,kim2026hbfroadmap} expose \gls{HBM} and \gls{HBF} as one physical address space with two regions.
The \gls{HBM} region holds latency-sensitive data that inference writes, such as the KV cache and the activations.
The \gls{HBF} region holds read-only data, such as the model weights, which a deployment writes into \gls{HBF} once~\cite{flint2027hpca}.
\hthree~\cite{ha2026h3} prefetches the weights of each layer one layer ahead, in an order that the deep learning framework fixes before execution~\cite{yuzuguler2025preserve}, into an \gls{SRAM} buffer in the \gls{HBM} base die that hides the flash page read latency.

\paratitle{Demand-Driven Burst Control in \flint}
\label{sec:background:flint}
Prior works~\cite{oliveira2026flintcal,oliveira2026flintarxiv,flint2027hpca,kyung2026kvhbf} show that such static prefetching of \gls{HBF} weights cannot keep up with \gls{MoE} models, because the routed experts of each token are known only at runtime.
\flint~\cite{flint2027hpca} instead proposes a demand-driven \gls{HBF} controller, which reads weights from \gls{HBF} only once a \gls{SM} has missed on them.
One page read senses only one page of one plane, which uses a small fraction of the bandwidth of the \gls{HBF} channels.
Therefore, a \flint \emph{burst} senses one page in each of the 512 planes of an \gls{HBF} stack (16 flash dies of 32 planes) at once, which makes \SI{2}{\mebi\byte} of contiguous weights available within one page-read latency~\cite{flint2027hpca}.
Such a burst is a \emph{demand read}, which streams through the \gls{HBM} base die to the \glspl{SM}~\cite{flint2027hpca}.
\flint controls the bursts of every \gls{HBF} stack with three mechanisms.
First, \flint coalesces in the \gls{HBF} base die the cache misses that target one burst, and its \emph{burst scheduler} picks which of these bursts to issue next.
Second, \flint interleaves consecutive bursts across the eight \gls{HBF} stacks of the package, so the bursts of one expert spread over all of them.
Third, \flint pipelines the bursts of each \gls{HBF} stack through two buffers.
A burst is sensed into the page buffers of the 512 planes of its \gls{HBF} stack, which together form its \emph{\gls{HBF} page buffer}, and streams from there to the \glspl{SM}.
When \flint senses the next burst of the same \gls{HBF} stack, the previous burst moves into the cache buffers of the same planes, which together form its \emph{\gls{HBF} cache buffer}, and finishes streaming from there.
This \emph{burst pipeline}~\cite{micheloni2010inside,higuchi20211tb,khakifirooz20211tb,cai2017vulnerabilities,park2022flash,park2021reducing} hides the page-read latency without a dedicated \gls{SRAM} staging buffer~\cite{flint2027hpca}.

\paratitle{Read Disturb and Refresh}
\label{sec:background:refresh}
In flash memory, every page read applies a high pass-through voltage to the unselected wordlines of its block, which shifts the threshold voltages of their flash cells~\cite{cai2012error,grupp2009characterizing,mielke2008bit,papandreou2014adaptive,takeuchi1999negative,ha2013read,cai2018reliability,cai2017vulnerabilities,papandreou2016effect,ha2016integrated,cooke2007nand,parnell2014modelling,cai2013error,ren2023read,zambelli2017uniform,li2020mitigating,liao2022read,yang2024comprehensive}.
This effect, called \emph{read disturb}, accumulates with the page reads of the block, and its impact grows with flash density~\cite{cai2015read,cai2017nand,park2026readdisturbssd}.
To keep the read-disturb errors of a block within the \gls{ECC} correction capability, the flash controller counts the page reads of each block~\cite{cai2015read,cai2017nand,park2021reducing,ha2016integrated}.
When the page reads of a block reach the \emph{read-disturb threshold} $N_\mathrm{d}$ (\num{1e6} for \gls{SLC} flash~\cite{cai2017nand,cai2015read,grupp2009characterizing,ha2013read}), a \emph{refresh} reads the block, corrects its errors, and rewrites the data into another block, whose page reads start again from zero~\cite{cai2012flash,cai2013error,cai2017nand,cai2018reliability,cai2015read,ha2013read,ha2016integrated,pan2012quasi,liu2013duracache,luo2015warm,luo2018heatwatch,luo2018improving,cai2017vulnerabilities,chun2025straw,lee2025dear,li2020mitigating,liao2022read,zhang2023cocktail}.
Refresh is costly for \gls{LLM} decode on \gls{HBF}, because every decode step reads the weights again and the page reads of their blocks grow with every generated token.
At the same time, a refresh of one \gls{SLC} block takes about \SI{54}{\milli\second}~\cite{flint2027hpca,cai2017nand,luo2018improving}, more than four orders of magnitude longer than a page read, and stalls every read of its plane while it runs~\cite{flint2027hpca}.
\flint removes this refresh stall with \emph{phantom-plane refresh}, which runs the program and erase operations of refresh in one spare plane per flash die, outside the planes that serve reads~\cite{flint2027hpca}.
However, phantom-plane refresh does not remove the wear of refresh, because every refresh still consumes one program/erase (P/E) cycle of its destination block.
A block tolerates a limited number of P/E cycles, its \emph{P/E cycle endurance}~\cite{cai2012flash,cai2013error,cai2017nand,koh2009nand,parnell2014modelling,sun2016exploring,tan2015cost,luo2015warm}.
\emph{Flash lifetime} is the time until the blocks of an \gls{HBF} stack exhaust their P/E cycle endurance.
Under ideal wear leveling~\cite{chang2004real,yang2014garbage,cai2017nand,cai2018reliability,gal2005algorithms,chang2007efficient,lim2010faster,zhou2015efficient,shin2009ftl,murugan2011rejuvenator,dharamjeet2022llsm,li2019pattern}, which spreads refreshes uniformly over the blocks, flash lifetime at a given token rate depends on the page reads per token of that \gls{HBF} stack.

\section{Motivation}
\label{sec:motivation}

\begin{figure}[ht]
  \centering
  \includegraphics[width=\columnwidth]{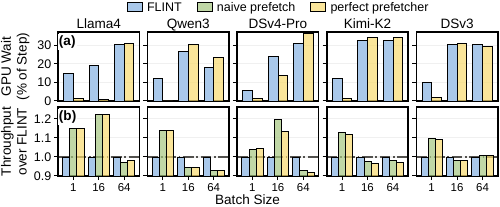}
  \caption{Share of a decode step in which the \gls{GPU} waits for the page reads of experts (a) and decode throughput improvement over \flint (b).}
  \label{fig:m1}
\end{figure}

\paratitle{The Effect of Dynamic Expert Selection on \gls{GPU} Execution}
\label{sec:motiv:idle}
\label{sec:motiv:accuracy}
The sparse and dynamic expert selection of \gls{MoE} models complicates data delivery from \gls{HBF}, because the \gls{GPU} knows the experts of an \gls{MoE} layer only \emph{after} the gate of that layer selects them. As a result, under a demand-driven \gls{HBF} controller, the \gls{GPU} waits for the page reads of these experts before it can run the expert kernels of that layer.
One way to address this issue is expert prefetching~\cite{eliseev2023mixtraloffload,zhang2025daop,fang2025fate,zhong2024adapmoe,tang2024hobbit,zhong2025hybrimoe}, which copies the weights of the predicted experts from \gls{HBF} into an \gls{HBM} expert cache \emph{prior} to their demand.
To quantify how long the \gls{GPU} waits for page reads under a state-of-the-art demand-driven \gls{HBF} controller (\flint~\cite{flint2027hpca}) and how much expert prefetching increases decode throughput, we analyze the decode steps of five \gls{MoE} models at batch sizes 1, 16, and 64, with 8K tokens of context (see \cref{sec:methodology} for our methodology).
We compare \flint with two prefetchers that write their prefetched experts into an \gls{HBM} expert cache with \gls{LRU} replacement. On a miss in this cache, a demand read also inserts its expert into the cache.
The \emph{perfect prefetcher} prefetches the exact experts that layer $L{+}1$ requires once, at expert prefetch point~1, because it uses a \emph{perfect predictor}, an ideal predictor that knows these experts at this point.
In contrast, \emph{naive prefetch}, like the prefetchers of \gls{MoE} offloading systems~\cite{eliseev2023mixtraloffload,xue2024moeinfinity}, follows two-stage prefetch (\cref{sec:background:predict}), which prefetches experts at expert prefetch points~1 and~2.
Fig.~\ref{fig:m1}(a) shows the time that the \gls{GPU} waits for the page reads of experts, as a fraction of a decode step, under \flint and under the perfect prefetcher.
Fig.~\ref{fig:m1}(b) shows the decode throughput improvement over \flint of naive prefetch and of the perfect prefetcher.

We make two key observations from Fig.~\ref{fig:m1}.
First, under \flint, the \gls{GPU} waits for the page reads of experts for 19\% of a decode step on average (up to 33\%) at batch sizes 1 and 16.
Second, at batch size~1, the perfect prefetcher reduces the time that the \gls{GPU} waits for page reads from 11.1\% to 1.3\% of a decode step on average, because it reads the experts of the next layer from \gls{HBF} while the current layer still computes.
As a result, it increases decode throughput by 10.7\% on average over \flint{}.
At batch size~16, the perfect prefetcher increases decode throughput only on Llama-4 Maverick and DeepSeek-V4-Pro, where it also reduces the time that the \gls{GPU} waits for page reads.
On the other three models, it does \emph{not} reduce the time that the \gls{GPU} waits for page reads and reaches only 0.94$\times$ to 0.98$\times$ the decode throughput of \flint.
The reason is that only 9\% to 12\% of its prefetched bursts serve a demand read.
We conclude that the \gls{GPU} waits for page reads during \gls{MoE} decode under a demand-driven \gls{HBF} controller, and that the perfect prefetcher removes most of this wait at batch size~1, but \emph{not} on four of the five models at batch size~16.
Next, we quantify the three limitations of naively enabling expert prefetching on an \gls{HBF}-equipped \gls{GPU} package, which explain its subpar decode throughput at batch size~16 and lead to flash wear.

\begin{figure}[ht]
  \centering
  \includegraphics[width=\columnwidth]{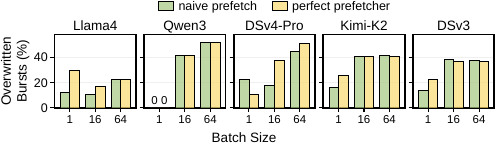}
  \caption{Share of prefetched bursts that demand reads overwrite in the \gls{HBF} page buffer, per model and batch size.}
  \label{fig:m2}
\end{figure}

\paratitle{Limitation 1: \gls{HBF} Reads Prefetched Experts from Flash Twice}
\label{sec:motiv:sink}
\gls{HBF} reads prefetched experts from flash twice because demand reads overwrite them in the \gls{HBF} page buffer.
Every prefetched burst is sensed into the \gls{HBF} page buffer of its \gls{HBF} stack~\cite{flint2027hpca} and streams from there into the \gls{HBM} expert cache (\cref{sec:background:flint}).
A demand read that needs the \gls{HBF} page buffer while a prefetched burst waits in it overwrites that burst before the burst reaches \gls{HBM}.
Fig.~\ref{fig:m2} shows the share of prefetched bursts that demand reads overwrite in the \gls{HBF} page buffer under naive prefetch and the perfect prefetcher, per model and batch size.
We make two key observations from Fig.~\ref{fig:m2}.
First, at batch size~16, demand reads overwrite 37\% to 42\% of the bursts that the perfect prefetcher prefetches on every model except Llama-4 Maverick.
Because the perfect prefetcher issues each prefetch once, the demand read of every overwritten burst reads that burst from flash a second time, while the \gls{GPU} waits.
On DeepSeek-V3, Qwen3-235B, and Kimi~K2, reading the overwritten bursts from flash a second time adds 23\% to 28\% to the page reads of \flint{}.
Second, at the same batch size, demand reads overwrite a similar share (38\% to 42\%) of the bursts that naive prefetch prefetches.
However, its second-stage prediction issues some of the overwritten prefetches again.
As a result, each overwritten burst that the \gls{GPU} reads is still read from flash twice, by its demand read or by the prefetch that is issued again.

\begin{figure}[ht]
  \centering
  \includegraphics[width=\columnwidth]{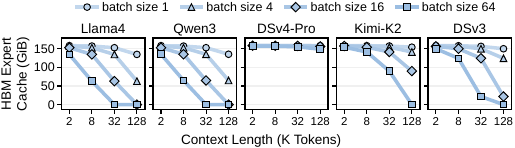}%
  \caption{\gls{HBM} capacity left for the \gls{HBM} expert cache.}
  \label{fig:m3}
\end{figure}

\paratitle{Limitation 2: Expert Weights Written to \gls{HBM} Compete for \gls{HBM} Capacity and Bandwidth}
\label{sec:motiv:landing}
On an \gls{HBF}-equipped \gls{GPU} package, the \gls{HBM} expert cache is limited to the \gls{HBM} capacity that the KV cache and the activations leave free.
Fig.~\ref{fig:m3} shows the \gls{HBM} capacity left for the \gls{HBM} expert cache against the context length, per model and batch size.
We make two key observations.
First, the capacity left for the \gls{HBM} expert cache shrinks with the batch size and the context length, because the KV cache grows with both.
At 128K tokens of context and batch size 64, the KV cache alone exceeds the \gls{HBM} of the \gls{GPU} package on four of the five models, so the deployment requires more \gls{GPU} packages or a KV cache tiered to flash~\cite{kyung2026kvhbf,park2026cbd}.
Even at 8K tokens of context, the \gls{HBM} expert cache of DeepSeek-V3 and Qwen3-235B at batch sizes 16 and 64 holds only 19\% to 65\% of the experts that one decode step reads.
Second, an \gls{HBM} expert cache that holds fewer experts than one decode step reads thrashes under an \gls{LRU} replacement policy~\cite{qureshi2007adaptive,jaleel2008adaptive,jaleel2010high,seshadri2012evicted,seshadri2015mitigating}, because the later layers of a decode step evict the experts that the next decode step reads again.
On DeepSeek-V3, Qwen3-235B, and Kimi~K2 at batch size~16, no burst that a decode step reads is still in the \gls{HBM} expert cache from the previous decode step.
To show this thrashing, we compare two replacement policies in the same \gls{HBM} expert cache (not shown).
On DeepSeek-V3 and Qwen3-235B, at most 4.2\% of the experts that a decode step reads hit in an \gls{HBM} expert cache with \gls{LRU} replacement, although the previous decode step read 51\% to 87\% of them.
When the cache instead evicts the least frequently accessed expert of the last 32 decode steps, 10\% to 53\% of them hit.
Every expert that the \gls{HBM} expert cache misses is read from \gls{HBF} and written into \gls{HBM} again.
With an \gls{HBM} expert cache of unlimited capacity, the perfect prefetcher reaches 1.37$\times$ to 1.48$\times$ the decode throughput of \flint on DeepSeek-V3, Qwen3-235B, and Kimi~K2 at batch size~16, instead of 0.94$\times$ to 0.98$\times$.
On Llama-4 Maverick, an unlimited capacity changes the decode throughput of the perfect prefetcher by less than 1\%.

\label{sec:motiv:writes}
Expert weights written to \gls{HBM} also compete with demand requests for \gls{HBM} bandwidth. A prefetched burst that reaches \gls{HBM} costs a write into the DRAM dies of \gls{HBM}.
In \gls{MoE} offloading systems~\cite{eliseev2023mixtraloffload,xue2024moeinfinity}, \gls{HBM} writes have little impact on decode throughput.
The reason is that the experts move from a slower memory tier into \gls{HBM} at tens of gigabytes per second, while \gls{HBM} is written at terabytes per second~\cite{eliseev2023mixtraloffload,xue2024moeinfinity}.
On an \gls{HBF}-equipped \gls{GPU} package, the eight \gls{HBF} stacks deliver up to 8~TB/s, the same peak bandwidth as the eight \gls{HBM} stacks, which also serve the KV cache and the activations (Table~\ref{tab:hw-params}).
Therefore, \gls{HBM} writes contend with demand requests for the bandwidth of the same \gls{HBM} stacks, an effect called \emph{write-caused interference}~\cite{lee2010dramaware,stuecheli2010virtual,lee2000eager,wang2012improving,seshadri2014dirty}.
These \gls{HBM} writes grow with the batch size, because, on average, a decode step reads 0.8\% to 6.3\% of the experts of an \gls{MoE} layer at batch size~1, but 10\% to 52\% at batch size~16.
As a result, write-caused interference makes the demand requests of the attention and expert kernels wait, which lengthens the decode step and lowers decode throughput (\cref{sec:eval:ablation}).

\begin{figure}[ht]
  \centering
  \includegraphics[width=\columnwidth]{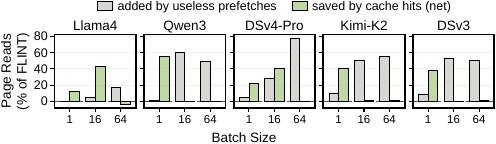}
  \caption{Page reads that naive prefetch adds and saves relative to \flint, per model and batch size.}
  \label{fig:m4}
\end{figure}

\paratitle{Limitation 3: Useless Prefetches Lead to Flash Wear}
\label{sec:motiv:wear}
A prefetch whose copy the \gls{GPU} reads from the \gls{HBM} expert cache is called a \emph{useful prefetch}.
A prefetch is useless when its expert is mispredicted, when a demand read overwrites its burst in the \gls{HBF} page buffer before the burst reaches \gls{HBM}, or when its copy is evicted before, or written into \gls{HBM} after, the demand read of its expert.
Useless prefetches lead to flash wear, because every page read of a useless prefetch disturbs its block~\cite{cai2015read,park2026readdisturbssd}, and every refresh that read disturb triggers consumes one P/E cycle of the block's P/E cycle endurance (\cref{sec:background:refresh}).
For a read-disturb threshold $N_\mathrm{d}$ of \num{1e6} page reads per block~\cite{cai2017nand,cai2015read,grupp2009characterizing,ha2013read} and \SI{4}{\kibi\byte} per page read, \gls{HBF} refreshes one block per \SI{3.8}{\gibi\byte} of flash read traffic.
Even the perfect prefetcher, which mispredicts no expert, issues useless prefetches that add 52\% to 60\% to the page reads of \flint on DeepSeek-V3, Qwen3-235B, and Kimi~K2 at batch size~16.
These page reads include those of the prefetches whose bursts demand reads overwrite in the \gls{HBF} page buffer.
Fig.~\ref{fig:m4} shows the page reads that naive prefetch adds with its useless prefetches and saves with hits in its \gls{HBM} expert cache, relative to \flint, per model and batch size.
We make two key observations.
First, at batch size~1, the \gls{HBM} expert cache of naive prefetch saves 13\% to 55\% of the page reads of \flint, more than its useless prefetches add.
As a result, naive prefetch reads fewer pages than \flint on all five models at batch size~1.
Second, at batch size~16, the useless prefetches of naive prefetch add 51\% to 60\% to the page reads of \flint on DeepSeek-V3, Qwen3-235B, and Kimi~K2.
Its \gls{HBM} expert cache saves at most 1.1\%, because it thrashes under \gls{LRU} replacement.
On these three models, naive prefetch is slower than \flint (Fig.~\ref{fig:m1}(b)) and also wears flash faster than \flint{}.
On Llama-4 Maverick and DeepSeek-V4-Pro, its \gls{HBM} expert cache still saves 40\% to 44\% of the page reads of \flint, more than its useless prefetches add.

\section{\prop Overview}
\label{sec:pacer}

\label{sec:pacer:overview}

\begin{figure*}[t]
  \centering
  \includegraphics[width=\textwidth]{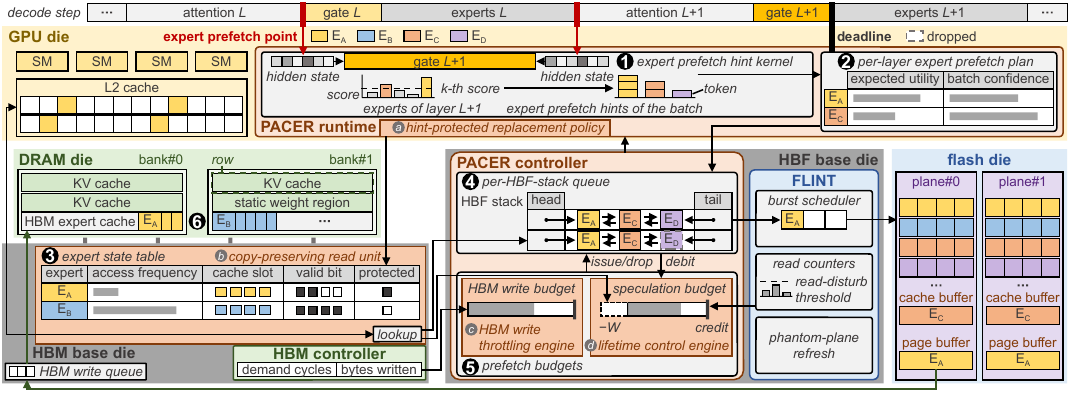}
  \caption{Overview of \prop.}
  \label{fig:overview}
\end{figure*}

Fig.~\ref{fig:overview} provides a high-level overview of \prop, its main components, and its execution flow.
In software, the \emph{\prop runtime} predicts the experts of the next \gls{MoE} layer with two-stage prefetch and manages the \gls{HBM} expert cache with the \emph{hint-protected replacement policy} (\lcircled{a} in Fig.~\ref{fig:overview}; \cref{sec:pacer:zones}). The \prop runtime is fused into kernels that the model already runs on the \gls{GPU} die.
The hint-protected replacement policy protects the experts that two-stage prefetch predicts from eviction. With an eviction policy called \emph{protection until first read}, we can keep every prefetched expert in the \gls{HBM} expert cache until the expert kernels of its layer finish.
In hardware, the \emph{\prop controller} on the \gls{HBM} base die and next to \flint's burst scheduler on the \gls{HBF} base die issues prefetch requests alongside demand reads and comprises three mechanisms.
First, the \emph{copy-preserving read unit} (\lcircled{b} in Fig.~\ref{fig:overview}; \cref{sec:pacer:copy}) on the \gls{HBM} base die checks whether the burst of each demand read is in the \gls{HBM} expert cache. It serves the demand read from the prefetched copy of its burst, holds it until that copy is written into \gls{HBM}, or forwards it to the \gls{HBF} stack of its burst. There, a demand read never overwrites a prefetched burst that waits in the \gls{HBF} page buffer.
Second, the \emph{\gls{HBM} write throttling engine} (\lcircled{c} in Fig.~\ref{fig:overview}; \cref{sec:pacer:slack}) keeps \gls{HBM} writes from delaying demand requests by limiting them to the \emph{\gls{HBM} write budget}, the \gls{HBM} bandwidth that demand requests leave available.
Third, the \emph{lifetime control engine} (\lcircled{d} in Fig.~\ref{fig:overview}; \cref{sec:pacer:lifetime}) keeps \prop from wearing flash faster than a demand-driven \gls{HBF} controller. It limits the page reads of useless prefetches on each \gls{HBF} stack to the \emph{speculation budget} of that \gls{HBF} stack, which is funded by the page reads that the \gls{HBM} expert cache saves on that \gls{HBF} stack.
\prop keeps the weights outside the routed experts (e.g., the attention weights and the shared experts) in the \emph{static weight region} of \gls{HBM}.

\paratitle{Execution Flow}
Fig.~\ref{fig:overview} shows the execution of \prop for one \gls{MoE} layer in five steps.
In the first step (\circled{1} in Fig.~\ref{fig:overview}; \cref{sec:pacer:zones}), the expert prefetch hint kernel of the \prop runtime predicts the experts of layer $L{+}1$ for each token at each expert prefetch point.
In the second step, it merges the predictions of the batch into the \emph{per-layer expert prefetch plan} (\circled{2}).
Each entry of the per-layer expert prefetch plan holds a prefetch candidate with its expected utility and its batch confidence.
All entries share one \emph{deadline}, the start of the expert kernels of their target layer.
In the third step, the hint-protected replacement policy gives each burst that \prop prefetches a burst-sized region of the \gls{HBM} expert cache, called a \emph{cache slot},\footnote{The \gls{HBM} expert cache is \emph{not} a hardware cache but an address range of \gls{HBM} that the \prop runtime manages as a pool of cache slots.} which it records in the \emph{expert state table} (\circled{3}; \cref{sec:pacer:zones} and \cref{sec:pacer:copy}). The expert state table is an \gls{SRAM} table on the \gls{HBM} base die that holds, for every expert of the model, its access frequency, the cache slots that hold its resident bursts, and whether it is protected from eviction.
In the fourth step, the \prop controller holds the prefetch requests of each \gls{HBF} stack in its \emph{per-HBF-stack queue} (\circled{4}), with one entry per burst of that \gls{HBF} stack that the \gls{HBM} expert cache can hold. Since each per-HBF-stack queue holds each burst at most once and only bursts that already have a cache slot, it never overflows.
Each prefetch request must fit the two \emph{prefetch budgets} (\circled{5}; \cref{sec:pacer:slack} and \cref{sec:pacer:lifetime}). The expert prefetch hint kernel selects prefetch candidates within the \gls{HBM} write budget, and the \prop controller hands a prefetch request to \flint's burst scheduler in deadline order~\cite{usui2016dash} only when the speculation budget of its \gls{HBF} stack allows it.
In the fifth step, an \gls{HBM} write stores each prefetched burst in its cache slot of the \gls{HBM} expert cache on the DRAM dies (\circled{6}; \cref{sec:pacer:zones} and \cref{sec:pacer:copy}). The \gls{HBM} write passes through the \gls{HBM} write queue on the \gls{HBM} base die, which holds \gls{HBM} writes until the DRAM dies write them.
The \gls{HBM} write throttling engine then updates the \gls{HBM} write budget from the counters of the \gls{HBM} controller, and the lifetime control engine updates the speculation budgets from the hits of the \gls{HBM} expert cache and \flint's per-block read counters.
The \prop runtime sends only the per-layer expert prefetch plan to the \prop controller, and the \prop controller sends back only the \gls{HBM} write budget.

\section{\prop Implementation}
\label{sec:mech}

\subsection{Hint-Protected Replacement Policy}
\label{sec:pacer:zones}

The \emph{hint-protected replacement policy} is the insertion and replacement policy that the \prop runtime uses for the \gls{HBM} expert cache~\cite{seshadri2015mitigating,jain2016back,jimenez2017multiperspective,wu2011ship,khan2010sampling,liu2008cache,hu2002timekeeping,wong2000modified,piquet2007exploiting,rivers1996reducing,rivers1998utilizing}.
It takes the \emph{expert prefetch hints} from the expert prefetch hint kernel and keeps the experts that a batch reads in the \gls{HBM} expert cache, even when it holds fewer experts than one decode step reads.
The hint-protected replacement policy exploits the expert prefetch hints of the latest expert prefetch point to protect the experts that they predict for the next layer from eviction.
Such an expert is called \emph{hint-protected}.

\prop implements the hint-protected replacement policy with four operations.
First, for each token, the expert prefetch hint kernel predicts the experts of layer $L{+}1$, each with its prefetch confidence~$p$ (\circled{1} in Fig.~\ref{fig:overview}).
As in prior gate-based prefetching~\cite{eliseev2023mixtraloffload,zhang2025daop,fang2025fate,zhong2024adapmoe,tang2024hobbit,zhong2025hybrimoe}, the expert prefetch hint kernel applies the gate of layer $L{+}1$ one layer early.
At expert prefetch point~1, it runs fused with the gate of layer $L$ and applies the gate of layer $L{+}1$ to the hidden state into gate $L$, which is still in the registers of the \glspl{SM}.
At expert prefetch point~2, it runs fused with the first kernel of layer $L{+}1$ and repeats this computation on the hidden state into layer $L{+}1$.
Its new prefetch confidences replace those of expert prefetch point~1.
Second, the expert prefetch hint kernel merges the expert prefetch hints of the batch per expert $e$ (\circled{2}).
An expert is a prefetch candidate of the batch when it is a prefetch candidate of at least one token of the batch.
The \emph{expected utility} $w_e$, the sum of the prefetch confidences over the tokens of the batch, estimates how many tokens read the expert in the decode step.
The \emph{batch confidence} $q_e = 1 - \prod_{t}(1 - p_{t,e})$ estimates the probability that at least one token of the batch reads the expert.
The expert prefetch hint kernel skips the bursts that are already resident in the \gls{HBM} expert cache or whose prefetch requests are in flight.
As a result, a partly resident expert remains a prefetch candidate for its other bursts.
The expert prefetch hint kernel sorts the remaining prefetch candidates by expected utility into the per-layer expert prefetch plan, and it breaks ties by batch confidence.
Third, when a new expert needs cache slots, the hint-protected replacement policy chooses a victim among the resident experts.
The expert state table keeps the \emph{access frequency} of each expert, the number of decode steps within a sliding window of 32 decode steps in which the expert was read.
Protection until first read keeps a prefetched expert in the \gls{HBM} expert cache until the expert kernels of its layer finish, because its low access frequency would otherwise make it the next victim.
Among the other resident experts, the hint-protected replacement policy evicts the experts that are not hint-protected first.
Within each group, it evicts the least frequently accessed expert first, and breaks ties in \gls{LRU} order.
Evicting an expert frees the cache slots of all its resident bursts.
Fourth, when a demand read misses in the \gls{HBM} expert cache, the \gls{HBM} base die also writes the bytes of its burst into a cache slot on their way to the \glspl{SM}.
When protection until first read keeps every resident expert, \prop drops a new prefetch request \emph{before} \gls{HBF} senses its burst, and a demand read that misses in the \gls{HBM} expert cache reads its burst from \gls{HBF} without writing the burst into a cache slot.
As a result, \emph{no} demand read waits and \emph{no} expert under protection until first read is evicted.

\subsection{Copy-Preserving Read Unit}
\label{sec:pacer:copy}
\begin{figure}[ht]
  \centering
  \includegraphics[width=\columnwidth]{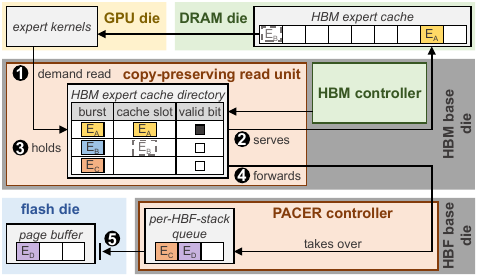}
  \caption{Copy-preserving read unit.}
  \label{fig:readunit}
\end{figure}

The \emph{copy-preserving read unit} comprises the \emph{\gls{HBM} expert cache directory}, the part of the expert state table (\cref{sec:pacer}) that maps each burst to its cache slot, and the logic that serves, holds, or forwards each demand read on the \gls{HBM} base die.
The goal of the copy-preserving read unit is to ensure that \gls{HBF} senses each burst of a correctly predicted expert at most once (\cref{sec:motiv:sink}).
Giving demand reads priority over prefetch requests alone \emph{cannot} meet the goal.
The \emph{key idea} of the copy-preserving read unit is to make the prefetch request of a burst the only request that senses it, so that a demand read waits for a prefetched burst instead of sensing it again or overwriting it in the \gls{HBF} page buffer.
The \gls{HBM} expert cache directory has one entry per burst of the model. At 19 bits per burst, the directory takes \SI{1.1}{\mebi\byte} for the largest model (\cref{sec:eval-area}). The entry maps the burst to the cache slot that the hint-protected replacement policy gives it and holds a \emph{valid bit}, which marks the burst as written into the \gls{HBM} expert cache.
The \gls{HBM} controller sets the valid bit when the burst is written into the \gls{HBM} expert cache.
The expert kernels read each expert at its \gls{HBF} address, as they do with \flint~\cite{flint2027hpca}, with one demand read per burst. For each demand read, the copy-preserving read unit executes two operations (Fig.~\ref{fig:readunit}).

First, it looks up the burst of the demand read in the \gls{HBM} expert cache directory (\circled{1}). Second, it serves, holds, or forwards the demand read.
If the valid bit is set, the copy-preserving read unit serves the demand read from the cache slot of the burst (\circled{2}).
If the prefetch request of the burst is in flight, it holds the demand read (\circled{3}) until the burst is written into \gls{HBM} and then serves it from the \gls{HBM} expert cache.
Otherwise, it forwards the demand read to the \gls{HBF} stack of the burst (\circled{4}), where the demand read takes over a queued prefetch request or the \gls{HBF} stack senses the burst.
In the \gls{HBF} stack, a demand read \emph{never} overwrites a prefetched burst that waits in the \gls{HBF} page buffer, and it waits until the \gls{HBF} page buffer is free (i.e., the \emph{page buffer wait}, \circled{5}).
As a result, no prefetched burst is overwritten in the \gls{HBF} page buffer.
A prefetched burst that reaches \gls{HBM} is also not read from flash again in its decode step, because protection until first read (\cref{sec:pacer:zones}) keeps it in the \gls{HBM} expert cache until the expert kernels of its layer finish.

\subsection{\gls{HBM} Write Throttling Engine}
\label{sec:pacer:slack}
\begin{figure}[ht]
  \centering
  \includegraphics[width=\columnwidth]{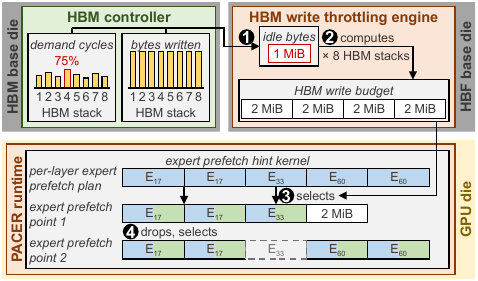}
  \caption{\gls{HBM} write throttling engine.}
  \label{fig:slack}
\end{figure}

The \emph{\gls{HBM} write throttling engine} on the \gls{HBF} base die comprises the \gls{HBM} write budget and the logic that forecasts it using two counters that the \gls{HBM} controller keeps for each \gls{HBM} stack. The first counts the cycles in which the \gls{HBM} stack serves demand requests, and the second counts the bytes written to it. The \gls{HBM} write budget covers the time from an expert prefetch point until the deadline, when the expert kernels of layer $L{+}1$ start.
The goal of the \gls{HBM} write throttling engine is to prefetch the prefetch candidates with the \emph{highest} expected utility \emph{without} delaying the demand requests of the \gls{HBM} stacks, because \gls{HBM} writes contend with demand requests for the bandwidth of the same \gls{HBM} stacks (\cref{sec:motiv:writes}).
The \gls{HBM} write throttling engine operates in four steps, as shown in Fig.~\ref{fig:slack}.

In the first step, the \gls{HBM} controller sends the two counters of each \gls{HBM} stack for the previous layer to the \gls{HBF} base die (\circled{1} in Fig.~\ref{fig:slack}).
In the second step, the \gls{HBM} write throttling engine computes the \gls{HBM} write budget (\circled{2}).
For each \gls{HBM} stack, it takes the \emph{idle share} of the previous layer, the share of the cycles in which the \gls{HBM} stack served no demand request, and assumes the same idle share until the deadline.
It then multiplies that share by the time until the deadline and by the write bandwidth of the \gls{HBM} stack, which the second counter gives, to obtain the \emph{idle bytes} of the \gls{HBM} stack.
Since the \gls{HBM} writes of prefetched experts arrive from the \gls{HBF} base die and are \emph{not} demand requests, the forecast does not shrink after a layer that prefetches many experts.
Because the \gls{HBM} controller interleaves every \gls{HBM} write over all \gls{HBM} stacks, the busiest \gls{HBM} stack runs out of available bandwidth first.
Therefore, the \gls{HBM} write budget is the idle bytes of the busiest \gls{HBM} stack times the number of \gls{HBM} stacks.
In the example of Fig.~\ref{fig:slack}, the busiest \gls{HBM} stack serves demand requests in 75\% of its cycles, which leaves \SI{1}{\mebi\byte} of idle bytes until the deadline, and the eight \gls{HBM} stacks set the \gls{HBM} write budget to \SI{8}{\mebi\byte} (four bursts).

In the third step, the expert prefetch hint kernel walks the per-layer expert prefetch plan from the top and selects each prefetch candidate (\circled{3}), as long as the bursts selected so far, including its own, fit within the \gls{HBM} write budget. The bursts of the selected prefetch candidates enter the per-HBF-stack queues as prefetch requests.
A prefetch candidate whose burst exceeds the remaining \gls{HBM} write budget is not prefetched at that expert prefetch point, and expert prefetch point~2 reconsiders it within the \gls{HBM} write budget that remains.
\prop drops a prefetch request that finds the \gls{HBM} write queue of its \gls{HBM} stack full, and the prefetch requests queued behind it wait until the \gls{HBM} write queue has room.
In the example, E$_{17}$ (two bursts) and E$_{33}$ (one burst, because its other burst is already resident) fit within the \gls{HBM} write budget.
The two bursts of E$_{60}$ exceed the \SI{2}{\mebi\byte} that E$_{17}$ and E$_{33}$ leave, so E$_{60}$ is not prefetched at expert prefetch point~1.
In the fourth step, at expert prefetch point~2, the expert prefetch hint kernel repeats the third step with the second-stage prediction (\circled{4}).
It first drops the unissued prefetch requests of expert prefetch point~1 whose experts the second-stage prediction no longer predicts, which returns their \gls{HBM} write budget.
It then selects the new prefetch candidates within the remaining \gls{HBM} write budget.
In the example, the second-stage prediction drops E$_{33}$, which returns \SI{2}{\mebi\byte}, and E$_{60}$ now fits within the \SI{4}{\mebi\byte} that remain.

\subsection{Lifetime Control Engine}
\label{sec:pacer:lifetime}
\begin{figure}[ht]
  \centering
  \includegraphics[width=\columnwidth]{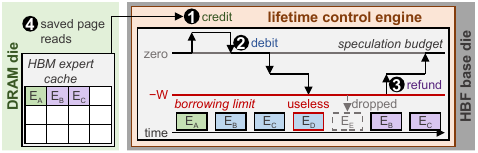}
  \caption{Lifetime control engine.}
  \label{fig:lifetime}
\end{figure}

The \emph{lifetime control engine} on the \gls{HBF} base die comprises the speculation budget of each \gls{HBF} stack and the logic that credits, debits, and refunds it.
A page read disturbs only the blocks of its own \gls{HBF} stack, so the lifetime control engine keeps one speculation budget per \gls{HBF} stack, counted in bursts of 512 page reads.
The goal of the lifetime control engine is to ensure that \prop wears flash no faster than a demand-driven \gls{HBF} controller in the long run, although every useless prefetch adds read disturb (\cref{sec:motiv:wear}).
The \emph{key idea} of the lifetime control engine is to exploit the page reads that the \gls{HBM} expert cache saves as the only budget for prefetching.
Doing so keeps the page reads of \prop on each \gls{HBF} stack within a constant of the page reads of a demand-driven \gls{HBF} controller, at any token rate and without a lifetime target.
The lifetime control engine executes three operations on the speculation budget of an \gls{HBF} stack (Fig.~\ref{fig:lifetime}).
First, it credits the speculation budget when the \gls{HBM} expert cache saves a burst of that \gls{HBF} stack (\circled{1} in Fig.~\ref{fig:lifetime}).
A burst counts as saved when the \gls{HBM} expert cache serves it and \emph{no} request senses it from flash in the same decode step.
A demand-driven \gls{HBF} controller senses such a burst at least once, so the credit never exceeds the page reads that the \gls{HBM} expert cache saves.
Because the lifetime control engine books the credit at the first hit, later layers of the same decode step can spend it.
It cancels the credit if a request senses the burst later in the decode step.
Second, it debits the speculation budget when a prefetch request issues (\circled{2}).
The speculation budget may fall below zero, down to a \emph{borrowing limit} of $-W$ bursts, where $W$ is the largest number of distinct expert bursts that one \gls{MoE} layer can read from one \gls{HBF} stack.
\prop drops a prefetch request whose debit would cross $-W$, instead of holding it until saved bursts repay the speculation budget.
Third, the lifetime control engine refunds the debit when the prefetch replaces a demand read (\circled{3}), that is, when its burst is served and no other request senses that burst in the decode step.
A useless prefetch keeps its debit, which later saved bursts repay, and a negative speculation budget is never reset.
Because every read of a resident burst from \gls{HBM} saves 512 page reads, the saved page reads (\circled{4}) grow with how often the batch reads the resident experts.
Since the hint-protected replacement policy keeps the most frequently accessed experts resident, 53\% to 90\% of the bursts that a decode step reads are already in the \gls{HBM} expert cache in steady state at batch size~1, and 33\% to 90\% at batch size~4, with the largest share on Llama-4 Maverick.
Therefore, at small batch sizes, the saved page reads are a large share of the page reads of a decode step, and they fund the speculation budget.

\section{Methodology}
\label{sec:methodology}

We evaluate \prop with the open-sourced \flint simulator~\cite{flint2027hpca,flintsim}.
The simulator is validated against real \gls{HBM} and \gls{GPU} hardware, and against MQSim~\cite{tavakkol2018mqsim} for \gls{HBF}.
As in \flint~\cite{flint2027hpca}, our energy model charges memory traffic per bit and \gls{GPU} arithmetic per operated byte (Table~\ref{tab:hw-params}). Every \gls{HBM} write of \prop costs the \gls{HBM} energy per bit, and the \gls{SRAM} that \prop adds leaks \SI{3.3}{\watt} per \gls{GPU} package.
Table~\ref{tab:hw-params} lists our system parameters.

\begin{table}[!h]
  \caption{Evaluated system configuration.}
  \label{tab:hw-params}
  \centering
  \fontsize{6}{7}\selectfont
  \renewcommand{\arraystretch}{0.8}
  \begin{tabular*}{\columnwidth}{@{}c@{\hspace{6pt}}l@{\extracolsep{\fill}}l@{}}
    \toprule
    \multirow{2}{*}{\textbf{GPU}} & B200 (Blackwell)~\cite{nvidia2025b200}; \num{144} \glspl{SM} at \SI{2.5}{\giga\hertz};\\
    & \num{11000} BF16 FLOPs/\gls{SM}/cycle (2$\times$ at FP8); MFU \num{0.5}; \emph{L2 cache:} \SI{126}{\mega\byte} at \SI{28.1}{\tera\byte\per\second}\\
    \midrule
    \textbf{HBM3e} & \SI{179}{\gibi\byte}, $8\times\SI{1}{\tera\byte\per\second}$ stacks~\cite{jedec2022hbm3}\\
    \midrule
    \multirow{3}{*}{\textbf{HBF}} & Gen-1 \gls{SLC}~\cite{sandisk2025hbf,ha2026h3}; $8\times$(\SI{512}{\gibi\byte}, \SI{1}{\tera\byte\per\second}) stacks;\\
    & \SI{4}{\kibi\byte} pages, \num{1024} pages/block; $t_R=\SI{2}{\micro\second}$;\\
    & \SI{2}{\mebi\byte} burst (\num{512} page reads), one page buffer and one cache buffer per plane\\
    \midrule
    \multirow{2}{*}{\textbf{Reliability}} & read disturb \num{1e6} reads/block~\cite{cai2017nand,cai2015read,grupp2009characterizing,ha2013read};\\
    & \num{1e5} P/E cycles/block (commodity-\gls{SLC} floor)\\
    \midrule
    \multirow{3}{*}{\textbf{\prop}} & \num{60} calibration bins; access frequency over \num{32} decode steps;\\
    & speculation budget credited with saved page reads;\\
    & \SI{16}{\mebi\byte} \gls{SRAM} \gls{HBM} write queue per \gls{HBM} stack\\
    \midrule
    \multirow{2}{*}{\textbf{Interconnect}} & NVLink, \num{18} links, \SI{450}{\giga\byte\per\second} per direction per \gls{GPU};\\
    & \SI{800}{\nano\second}/hop, per-layer barrier convergence\\
    \midrule
    \multirow{3}{*}{\textbf{Energy}} & \gls{GPU} \SI{1000}{\watt} TDP / \SI{400}{\watt} sync spin / \SI{100}{\watt} idle;\\
    & ALU \SI{0.32}{\pico\joule\per\byte}~\cite{park2024attacc}; latency-hiding buffer leakage \SI{50}{\milli\watt};\\
    & \emph{Per bit:} \gls{HBM} \num{4}, \gls{HBF} read \num{20}, \gls{HBF} program \num{100}, \gls{D2D} \num{1}, NVLink \num{1.3}~\si{\pico\joule\per\bit}~\cite{park2024attacc}\\
    \bottomrule
  \end{tabular*}
\end{table}

\paratitle{Workloads}
We evaluate \prop on five frontier \gls{MoE} models, namely DeepSeek-V3~\cite{liu2024deepseek}, DeepSeek-V4-Pro~\cite{deepseekai2026deepseekv4}, Qwen3-235B-A22B~\cite{yang2025qwen3}, Llama-4 Maverick~\cite{meta2025llama}, and Kimi~K2~\cite{team2025kimi}.
Each model runs at its native data precision.
We generate full-model decode traces with the WSE workload generator~\cite{wseworkload}.
We evaluate context lengths of 2K, 8K, 32K, and 128K tokens and batch sizes of 1, 4, 16, and 64.
We capture the routed experts of each model from a \emph{real} \gls{GPU} deployment serving MMLU~\cite{hendrycks2020measuring}, drive \emph{every} trace with them, and warm the \gls{HBM} expert cache of every design that keeps one by functional warming~\cite{wunderlich2003smarts}.
We fit the calibration bins of the prefetch confidence separately on each half of the captured decode steps, and every decode step uses the calibration bins of the other half.

\paratitle{Baselines}
We compare \prop against three designs.
\li~\flint~\cite{flint2027hpca}, a demand-driven \gls{HBF} controller.
\lii~\hthree~\cite{ha2026h3}, an \gls{HBF}-based design that stages bursts in the two rows of a double-buffered \gls{LHB} on the \gls{HBM} base die, from static hints that the deep learning framework emits one layer ahead.
\liii~\gls{HBM}-only min-fit, which holds the whole model in aggregate \gls{HBM} with \emph{no} \gls{HBF} tier, sharded across the fewest \gls{GPU} packages that hold the weights alone.
For every design, where the KV cache exceeds the memory capacity a \gls{GPU} package has left, we annotate the cell as \emph{capacity-infeasible} rather than re-sharding the model.
\prop with the perfect predictor (\cref{sec:motiv:idle}) prefetches exactly the experts that the decode step selects.

\paratitle{Metrics}
We evaluate decode throughput in tokens per second, energy per token, and flash lifetime in tokens served, which depends on the page reads per token of the busiest \gls{HBF} stack (\cref{sec:background:refresh}). We compare the decode step time with a \SI{50}{\milli\second} \gls{TPOT} \gls{SLO}.
\prop issues \emph{no} prefetches during prefill, which reads every expert of each layer.
Therefore, we evaluate decode only.

\section{Evaluation}
\label{sec:eval}

\subsection{Performance Analysis}
\label{sec:eval:perf}
\begin{figure*}[t]
  \centering
  \includegraphics[width=\textwidth]{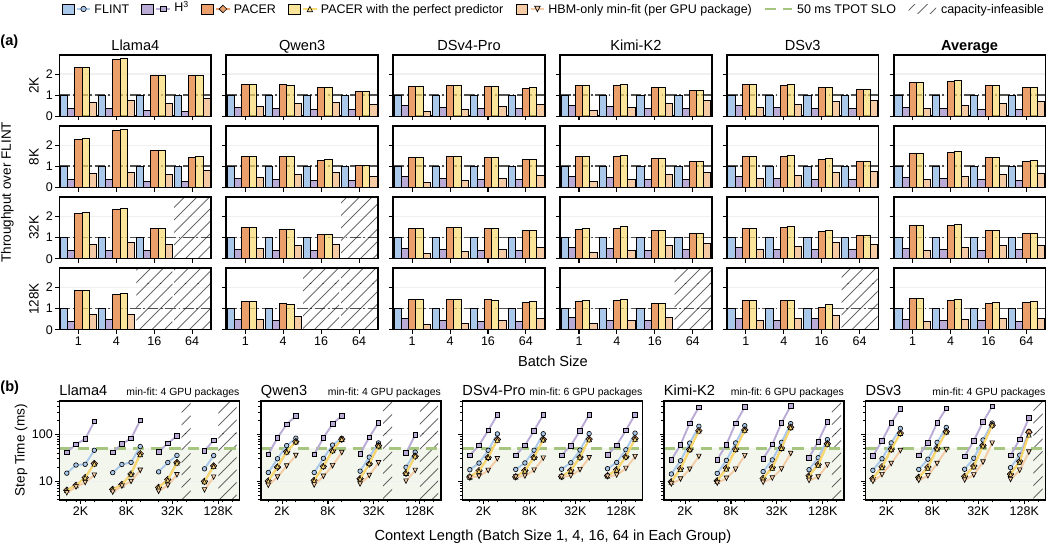}
  \caption{Decode throughput over \flint (a) and decode step time (b). Hatched cells are capacity-infeasible.}
  \label{fig:perf}
\end{figure*}

\paratitle{Decode Throughput}
Fig.~\ref{fig:perf}(a) shows the decode throughput of each design at the four context lengths, normalized to \flint~\cite{flint2027hpca}.
We make five observations.
First, \prop improves decode throughput over \flint, over \hthree~\cite{ha2026h3}, and per \gls{GPU} package over \gls{HBM}-only min-fit by 1.46$\times$, 3.56$\times$, and 2.82$\times$ on average (up to 2.71$\times$, 7.97$\times$, and 5.92$\times$).
This is because \prop serves 79.8\% of the expert reads from the \gls{HBM} expert cache on average.
\prop improves decode throughput the most over \hthree, whose static hints from the deep learning framework cannot predict an expert before the gate has run (\cref{sec:background:exec}).
Second, on DeepSeek-V3, Qwen3-235B, and Kimi~K2, prefetching increases decode throughput over \prop \emph{without prefetching}, which keeps the \gls{HBM} expert cache and the static weight region of \prop but prefetches nothing, by 1.03$\times$ at batch size~1, 1.10$\times$ at batch size~4, and 1.07$\times$ at batch size~16 on average. This is because it shortens the time that the \gls{GPU} waits for the page reads of experts from 3.8\% to 0.7\% of a decode step at batch size~1, from 14.1\% to 5.3\% at batch size~4, and from 20.1\% to 14.1\% at batch size~16.
Third, \prop reaches 98.9\% of the decode throughput of \prop with the perfect predictor on average and comes within 4.4\% of it, except on DeepSeek-V3 at batch size~16 with 128K tokens of context (12.1\%), where the lifetime control engine drops 97.6\% of its prefetch requests.
Fourth, the improvement of \prop over \gls{HBM}-only min-fit per \gls{GPU} package decreases as the batch size grows, from 3.73$\times$ at batch size~1 to 1.76$\times$ at batch size~64 on average on DeepSeek-V3, Qwen3-235B, and Kimi~K2, from 3.21$\times$ to 2.00$\times$ on Llama-4 Maverick, and from 5.86$\times$ to 2.39$\times$ on DeepSeek-V4-Pro.
Fifth, the improvement of \prop over \flint decreases as the context length grows, from 1.52$\times$ at 2K tokens of context to 1.37$\times$ at 128K on average.
This is because the KV cache grows with the context length and leaves less \gls{HBM} capacity for the \gls{HBM} expert cache.

\paratitle{Decode Step Time}
Fig.~\ref{fig:perf}(b) shows the decode step time of each design at each context length against the \SI{50}{\milli\second} \gls{TPOT} \gls{SLO}.
Every design except \gls{HBM}-only min-fit uses one \gls{GPU} package.
We make three observations.
First, \prop raises the largest batch size that meets the \gls{TPOT} \gls{SLO} by 4$\times$ over \flint on 6 of the 20 pairs of model and context length, all with 2K or 8K tokens of context, and leaves it unchanged on the others. Second, \prop meets the \gls{SLO} at a 4$\times$ to 64$\times$ larger batch size than \hthree, which meets it only at batch size~1. Third, one \gls{GPU} package with \prop meets the \gls{SLO} at the same largest batch size as the four \gls{GPU} packages of \gls{HBM}-only min-fit on 5 of the 20 pairs (Llama-4 Maverick at every context length and Qwen3-235B with 128K tokens of context). On the other 15 pairs, \gls{HBM}-only min-fit meets it at a larger batch size, but with four \gls{GPU} packages, or six on Kimi~K2 and DeepSeek-V4-Pro.

\subsection{Energy Analysis}
\label{sec:eval:energy}

\begin{figure}[ht]
  \centering
  \includegraphics[width=\columnwidth]{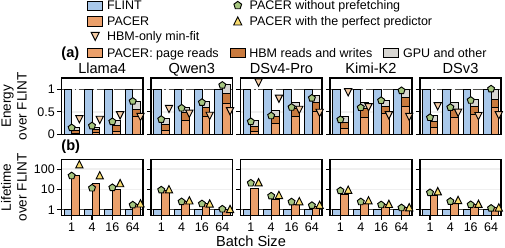}
  \caption{Energy per token (a) and flash lifetime (b) relative to \flint, at 8K tokens of context.}
  \label{fig:wear}
\end{figure}

Fig.~\ref{fig:wear}(a) splits the energy per token of \prop by component and shows the totals of \prop without prefetching and \gls{HBM}-only min-fit, normalized to \flint.
We make three observations.
First, \prop spends 0.55$\times$ the energy per token of \flint, 0.20$\times$ that of \hthree, and 1.02$\times$ that of \gls{HBM}-only min-fit, on average.
This is because page reads take 73.1\% of the energy per token of \flint on average but only 42.0\% of that of \prop, whose \gls{HBM} expert cache and static weight region save page reads.
Second, prefetching trades energy per token for decode throughput (\cref{sec:eval:perf}). On DeepSeek-V3, Qwen3-235B, and Kimi~K2, it adds 13\% to the energy per token of \prop at batch size~1, 10\% at batch size~4, and 2\% at batch size~16 on average, and it adds energy at every context length. On DeepSeek-V4-Pro, it adds as much as 27\%.
This is because (i) \prop writes every prefetched expert into \gls{HBM} and reads it back, whereas a demand read that misses goes directly from \gls{HBF} to the \gls{GPU}, and (ii) useless prefetches add page reads at batch size~1 and, on average, at batch size~4.
Third, \prop spends less energy per token than \gls{HBM}-only min-fit at batch size~1, at most 0.80$\times$ of it, but more at batch size~16 on every model except Llama-4 Maverick, where it spends at most 0.99$\times$ of it. This is because \gls{HBM}-only min-fit reads no flash, and an \gls{HBF} read costs five times the energy per bit of an \gls{HBM} read.

\subsection{Lifetime Analysis}
\label{sec:eval:lifetime}
We evaluate whether \prop wears flash faster than \flint through read disturb~\cite{cai2015read,cai2017nand,park2026readdisturbssd}.
Fig.~\ref{fig:wear}(b) shows the flash lifetime, in tokens served, of \prop, \prop without prefetching, and \prop with the perfect predictor, normalized to \flint, from the page reads per token of the busiest \gls{HBF} stack (\cref{sec:methodology}).
We make four observations.
First, \prop extends flash lifetime by 3.54$\times$ over \flint on average, because it spends only 28.3\% of the page reads per token of \flint on the busiest \gls{HBF} stack. It spends fewer page reads per token than \flint on every \gls{HBF} stack at every configuration that we compare.
Second, \prop extends flash lifetime the most at small batch sizes.
On average, \prop spends 9.7\%, 28.8\%, 45.5\%, and 69.1\% of the page reads per token of \flint at batch sizes 1, 4, 16, and 64, because it serves 95.6\% of the expert reads from the \gls{HBM} expert cache at batch size~1 and only 58.7\% at batch size~64.
Third, prefetching also trades flash lifetime for decode throughput.
\prop reaches 0.91$\times$ the flash lifetime of \prop without prefetching on average and 0.77$\times$ at batch size~1, because useless prefetches add page reads, and their share of its prefetches is largest at batch size~1 on every model, from 16.9\% to 71.4\%.
Fourth, \prop extends flash lifetime the least on Qwen3-235B at batch size~64 with 8K tokens of context, by only 1.06$\times$, because there it serves only 35.0\% of the expert reads from the \gls{HBM} expert cache, and \prop without prefetching serves none.

\subsection{Comparison with Off-Package Memory}
\label{sec:eval:offpkg}
\begin{figure}[ht]
  \centering
  \includegraphics[width=\columnwidth]{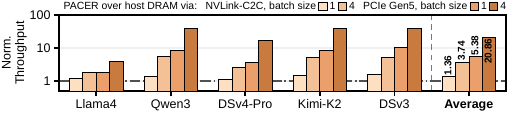}
  \caption{Decode throughput of \prop on \gls{HBF} over \prop with the routed experts in host DRAM.}
  \label{fig:offpkg}
\end{figure}

Fig.~\ref{fig:offpkg} shows the decode throughput of \prop on \gls{HBF} at 8K tokens of context, normalized to a version of \prop that keeps the routed experts in host DRAM, as in \gls{MoE} offloading systems~\cite{eliseev2023mixtraloffload,xue2024moeinfinity,song2024promoe,tang2024hobbit,sheng2023flexgen,aminabadi2022deepspeed}, and reads them over NVLink-C2C (\SI{450}{\giga\byte\per\second})~\cite{evans2022grace,fusco2024understanding} or over PCIe Gen5 x16 (\SI{64}{\giga\byte\per\second})~\cite{pcisig2019pcie5,neugebauer2018understanding}.
Both off-package configurations keep the \gls{HBM} expert cache and the static weight region of \prop, and they run without the lifetime control engine, because host DRAM does not wear out from reads.
We make two observations.
First, at batch sizes~1 and~4, \prop on \gls{HBF} improves decode throughput on average by 1.36$\times$ and 3.74$\times$ over host DRAM behind NVLink-C2C and by 5.38$\times$ and 20.86$\times$ over host DRAM behind PCIe Gen5. This is because transferring experts from host DRAM takes most of the decode step on DeepSeek-V3, Qwen3-235B, and Kimi~K2.
On these three models, the 19\% to 58\% of the expert bytes of a decode step that cross the link between host DRAM and the \gls{GPU} keep this link busy for at least 85\% of the decode step.
Second, \prop on \gls{HBF} improves decode throughput the least on Llama-4 Maverick and DeepSeek-V4-Pro, down to 1.12$\times$ over NVLink-C2C on DeepSeek-V4-Pro at batch size~1. This is because their decode steps read only \SI{2.9}{\gibi\byte} and \SI{11.3}{\gibi\byte} of experts at batch size~1, against 19 to \SI{27}{\gibi\byte} on the other three models. Therefore, the link between host DRAM and the \gls{GPU} is busy for only 31\% to 69\% of the decode step on Llama-4 Maverick, except over PCIe Gen5 at batch size~4 (89\%), and for 57\% on DeepSeek-V4-Pro over NVLink-C2C at batch size~1.

\subsection{Ablation Analysis}
\label{sec:eval:ablation}

\begin{figure}[ht]
  \centering
  \includegraphics[width=\columnwidth]{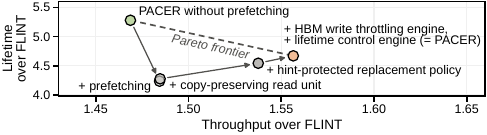}
  \caption{Pareto analysis of decode throughput and flash lifetime, normalized to \flint.}
  \label{fig:ablation}
\end{figure}

Fig.~\ref{fig:ablation} shows the flash lifetime and decode throughput of each design at 8K tokens of context, normalized to \flint, as we add the mechanisms of \prop one at a time to \prop without prefetching.
We make five observations.
First, \prop is on the Pareto frontier on average and on every model. On average, \prop without prefetching is the other end of the frontier, with 1.13$\times$ the flash lifetime of \prop at 0.94$\times$ its decode throughput, and both ends reach more than 4$\times$ the flash lifetime of \flint.
Second, prefetching improves decode throughput by up to 1.07$\times$ and, on average, replaces 28\% of demand page reads, but alone it reaches only 0.80$\times$ the flash lifetime of \prop without prefetching and writes 1.51$\times$ as much to \gls{HBM}.
Third, the copy-preserving read unit stops demand reads from overwriting prefetched bursts (up to 11.5\% of them) and improves flash lifetime by up to 1.11$\times$ at the same decode throughput (within 0.6\%).
Fourth, the hint-protected replacement policy and the \gls{HBM} write throttling engine move the design back to the frontier. The hint-protected replacement policy improves decode throughput by 1.04$\times$ and flash lifetime by 1.06$\times$ on average, because protection until first read halves the share of useless prefetches.
The \gls{HBM} write throttling engine reduces the page reads of useless prefetches by 41\% and the \gls{HBM} writes by 7\% on average at batch size~16.
Fifth, the lifetime control engine costs no decode throughput at 8K tokens of context, where it drops no prefetch request.

\subsection{Area Analysis}
\label{sec:eval-area}
We estimate the area of all added \gls{SRAM} structures with CACTI~\cite{cacti,muralimanohar2007optimizing} at \SI{22}{\nano\meter} and project it to \SI{7}{\nano\meter} with the area-scaling factors of~\cite{stillmaker2017Scaling}. Table~\ref{tab:state} lists the area cost of each component.
In each \gls{HBM} base die, \prop adds at most \SI{6.13}{\milli\meter\squared} at \SI{7}{\nano\meter} (\SI{22.1}{\milli\meter\squared} at \SI{22}{\nano\meter}), of which the \gls{HBM} write queue accounts for \SI{5.71}{\milli\meter\squared}.
We size this queue at \SI{16}{\mebi\byte}, with which \prop drops at most 4.6\% of its prefetch requests because the queue is full.
In each \gls{HBF} base die, \prop adds at most \SI{0.14}{\milli\meter\squared} at \SI{7}{\nano\meter} (\SI{0.50}{\milli\meter\squared} at \SI{22}{\nano\meter}), at most 3.6\% of what \flint adds there~\cite{flint2027hpca}.

\begin{table}[ht]
  \caption{\prop area overhead.}
  \label{tab:state}
  \centering
  \footnotesize
  \setlength{\tabcolsep}{3pt}
  \renewcommand{\arraystretch}{0.95}
  \begin{tabularx}{\columnwidth}{@{}l>{\raggedright\arraybackslash}X r r@{}}
    \toprule
    \textbf{Location} & \textbf{Structure} & \textbf{Size} & \textbf{Area} \\ \multicolumn{4}{@{}r@{}}{(mm$^2$ at \SI{7}{\nano\meter})} \\
    \midrule
    \multirow{3}{*}{\shortstack[l]{\gls{HBM} base die\\(\gls{SRAM})}} & expert state table: access frequency & \SI{90}{\kibi\byte} & 0.04 \\
     & expert state table: \gls{HBM} expert cache directory & \SI{1.1}{\mebi\byte} & 0.38 \\
     & \gls{HBM} write queue & \SI{16}{\mebi\byte} & 5.71 \\ & \textbf{Total} & & \textbf{6.13} \\
    \midrule
    \multirow{2}{*}{\shortstack[l]{\gls{HBF} base die\\(\gls{SRAM})}} & per-HBF-stack queue & \SI{369}{\kibi\byte} & 0.14 \\
     & \gls{HBM} write throttling and lifetime control engines & $<$\SI{1}{\kibi\byte} & $<$0.01 \\ & \textbf{Total} & & \textbf{0.14} \\
    \bottomrule
  \end{tabularx}
\end{table}

\section{Related Work}
\label{sec:related}

\paratitle{\gls{HBF}-Based Systems}
Several recent works attach \gls{HBF} to a \gls{GPU} or project the capacity, bandwidth, and latency of future \gls{HBF} devices~\cite{ha2026h3,suh2026hbfworkload,kim2026hbfroadmap,park2026cbd,kyung2026kvhbf,flashaccel2026,flint2027hpca,son2026exploring,atassi2026hma}.
\hthree~\cite{ha2026h3} stages bursts in a double-buffered \gls{LHB} on the \gls{HBM} base die from static hints, which cannot predict the experts that a gate selects at runtime.
A very recent work, HyPAIC~\cite{ha2026hypaic}, stores the weights of \gls{MoE} models in \gls{HBF} and also briefly discusses prefetching routed experts, but without a concrete realization. Its evaluation assumes a prefetch hit rate instead of predicting experts.
SlipStream~\cite{saxena2027slipstream} stages the weight pages that \gls{GPU} kernels read from \gls{HBF} into a buffer on the \gls{HBM} base dies, in the order in which the kernels read them. For \gls{MoE} models, it stages an expert only after the gate selects it, so it does not prefetch the experts of upcoming layers, and every decode step reads all the weights that it uses from \gls{HBF}.
Park et al.~\cite{park2026cbd} keep the weights in \gls{HBM} and place the KV cache on flash, and Kyung et al.~\cite{kyung2026kvhbf} analyze the endurance of \gls{HBF} under KV cache writes.
\flint~\cite{flint2027hpca}, the \gls{HBF} counterpart of a \gls{SSD} controller~\cite{tavakkol2018flin,kim2021decoupled,gupta2009dftl,jiang2011s,sun2023leaftl,xue2022softssd}, is the demand-driven controller that serves bursts from the page buffers and cache buffers of the flash dies and removes the refresh stall with phantom-plane refresh. \prop builds on \flint.
None of these works specifies how to predict the dynamically selected experts to prefetch from \gls{HBF}, or accounts for the \gls{HBF} page buffer, the \gls{HBM} capacity, the \gls{HBM} write, and the page reads of a prefetch.

\paratitle{Expert Offloading and Prefetching}
Many prior works offload \gls{MoE} experts to host memory or storage and prefetch them into \gls{GPU} memory ahead of demand~\cite{eliseev2023mixtraloffload,xue2024moeinfinity,song2024promoe,tang2024hobbit,sheng2023flexgen,zhong2024adapmoe,kamahori2025fiddler,chen2025ktransformers,fang2025fate,duoserve2025,finemoe2026,seqmoe2026,spmoe2025,angelopoulos2025layeredpaging,skliar2025cacheconditional}.
They predict the experts of later layers from the hidden state~\cite{eliseev2023mixtraloffload,song2024promoe,tang2024hobbit}, from traces of past requests~\cite{xue2024moeinfinity,finemoe2026}, or from a model that selects experts one layer early~\cite{cai2024readme,hwang2024pregated}, and they limit prefetches to meet per-layer deadlines on a shared link~\cite{seqmoe2026,spmoe2025}.
In all of these systems, a prefetched expert crosses a link~\cite{evans2022grace,fusco2024understanding,pcisig2019pcie5,neugebauer2018understanding} with one to two orders of magnitude less bandwidth than \gls{HBM}, and the system writes it into \gls{HBM}.
On an \gls{HBF}-equipped \gls{GPU} package, demand reads overwrite the prefetched experts of these systems in the \gls{HBF} page buffer, which \glspl{SSD} prevent with an extra latch, data register, or buffer on the flash die~\cite{manohar2018rla,mathada2021readsuspend,deliseo2024cachectx,buxton2023pagebuffer}, their \gls{HBM} expert cache competes with the KV cache for \gls{HBM} capacity, and their useless prefetches lead to flash wear (\cref{sec:motivation}).
Their \gls{HBM} writes also contend with demand requests (\cref{sec:motiv:writes}).
\prop can be combined with hardware that moves compute to the experts~\cite{yun2024duplex,kim2024monde} or replicates and migrates experts across \gls{GPU} packages~\cite{patterns2026isca,deepseek2025eplb,director2026}.

\section{Conclusion}
\label{sec:conclusion}

We introduce \prop, a hardware/software co-designed mechanism that prefetches and caches \gls{MoE} experts from \gls{HBF}.
The \emph{key idea} of \prop is to make expert prefetching resource-aware, so that a prefetch uses only the \gls{HBM} bandwidth that the \gls{GPU} leaves idle, the \gls{HBM} capacity that the KV cache does not occupy, and the page reads that the \gls{HBM} expert cache saves.
\prop leverages this key idea in software and in hardware.
Our evaluation on five frontier \gls{MoE} models shows that \prop improves decode throughput by 1.46$\times$ and 3.56$\times$ on average (up to 2.71$\times$ and 7.97$\times$) over \flint and \hthree, respectively.

\balance
{
  \bstctlcite{IEEEexample:BSTcontrol}
  \let\OLDthebibliography\thebibliography
  \renewcommand\thebibliography[1]{
    \OLDthebibliography{#1}
    \setlength{\parskip}{0pt}
    \setlength{\itemsep}{0pt}
  }
  \bibliographystyle{IEEEtran}
  \bibliography{refs,refs_new}

\begin{thebibliography}{100}
\providecommand{\url}[1]{#1}
\csname url@samestyle\endcsname
\providecommand{\newblock}{\relax}
\providecommand{\bibinfo}[2]{#2}
\providecommand{\BIBentrySTDinterwordspacing}{\spaceskip=0pt\relax}
\providecommand{\BIBentryALTinterwordstretchfactor}{4}
\providecommand{\BIBentryALTinterwordspacing}{\spaceskip=\fontdimen2\font plus
\BIBentryALTinterwordstretchfactor\fontdimen3\font minus \fontdimen4\font\relax}
\providecommand{\BIBforeignlanguage}[2]{{%
\expandafter\ifx\csname l@#1\endcsname\relax
\typeout{** WARNING: IEEEtran.bst: No hyphenation pattern has been}%
\typeout{** loaded for the language `#1'. Using the pattern for}%
\typeout{** the default language instead.}%
\else
\language=\csname l@#1\endcsname
\fi
#2}}
\providecommand{\BIBdecl}{\relax}
\BIBdecl

\bibitem{vaswani2017attention}
A.~Vaswani \emph{et~al.}, ``{Attention Is All You Need},'' in \emph{NeurIPS}, 2017.

\bibitem{brown2020language}
T.~Brown \emph{et~al.}, ``{Language Models Are Few-Shot Learners},'' \emph{NeurIPS}, 2020.

\bibitem{achiam2023gpt4}
{OpenAI}, ``{GPT-4 Technical Report},'' arXiv:2303.08774 [cs.CL], 2023.

\bibitem{dubey2024llama3}
A.~Grattafiori \emph{et~al.}, ``{The {Llama~3} Herd of Models},'' arXiv:2407.21783 [cs.AI], 2024.

\bibitem{kaplan2020scaling}
J.~Kaplan \emph{et~al.}, ``{Scaling Laws for Neural Language Models},'' arXiv:2001.08361 [cs.LG], 2020.

\bibitem{deepseekai2026deepseekv4}
A.~Xu \emph{et~al.}, ``{DeepSeek-V4: Towards Highly Efficient Million-Token Context Intelligence},'' arXiv:2606.19348 [cs.CL], 2026.

\bibitem{liu2024deepseek}
A.~Liu \emph{et~al.}, ``{DeepSeek-V3 Technical Report},'' arXiv:2412.19437 [cs.CL], 2024.

\bibitem{gholami2024airadar}
A.~Gholami \emph{et~al.}, ``{AI and Memory Wall},'' \emph{IEEE Micro}, 2024.

\bibitem{sevilla2022compute}
J.~Sevilla \emph{et~al.}, ``{Compute Trends Across Three Eras of Machine Learning},'' in \emph{IJCNN}, 2022.

\bibitem{pope2023efficiently}
R.~Pope \emph{et~al.}, ``{Efficiently Scaling Transformer Inference},'' in \emph{MLSys}, 2023.

\bibitem{kwon2023efficient}
W.~Kwon \emph{et~al.}, ``{Efficient Memory Management for Large Language Model Serving with PagedAttention},'' in \emph{SOSP}, 2023.

\bibitem{yang2025qwen3}
A.~Yang \emph{et~al.}, ``{Qwen3 Technical Report},'' arXiv:2505.09388 [cs.CL], 2025.

\bibitem{meta2025llama}
{Meta AI}, ``{The Llama 4 Herd: The Beginning of a New Era of Natively Multimodal AI Innovation},'' \url{https://ai.meta.com/blog/llama-4-multimodal-intelligence/}, 2025.

\bibitem{team2025kimi}
{Kimi Team} \emph{et~al.}, ``{Kimi K2: Open Agentic Intelligence},'' arXiv:2507.20534 [cs.LG], 2025.

\bibitem{nvidia2025b200}
\BIBentryALTinterwordspacing
{NVIDIA}, ``{NVIDIA Blackwell Architecture Technical Brief},'' 2025. [Online]. Available: \url{https://resources.nvidia.com/en-us-blackwell-architecture/blackwell-architecture-technical-brief}
\BIBentrySTDinterwordspacing

\bibitem{shoeybi2019megatron}
M.~Shoeybi \emph{et~al.}, ``{Megatron-{LM}: Training Multi-Billion Parameter Language Models Using Model Parallelism},'' arXiv:1909.08053 [cs.CL], 2019.

\bibitem{huang2019gpipe}
Y.~Huang \emph{et~al.}, ``{GPipe: Efficient Training of Giant Neural Networks using Pipeline Parallelism},'' \emph{NeurIPS}, 2019.

\bibitem{fedus2022switch}
W.~Fedus \emph{et~al.}, ``{Switch Transformers: Scaling to Trillion Parameter Models with Simple and Efficient Sparsity},'' \emph{JMLR}, 2022.

\bibitem{lepikhin2020gshard}
D.~Lepikhin \emph{et~al.}, ``{GShard: Scaling Giant Models with Conditional Computation and Automatic Sharding},'' arXiv:2006.16668 [cs.CL], 2020.

\bibitem{aminabadi2022deepspeed}
R.~Y. Aminabadi \emph{et~al.}, ``{DeepSpeed Inference: Enabling Efficient Inference of Transformer Models at Unprecedented Scale},'' in \emph{SC}, 2022.

\bibitem{yu2022orca}
G.-I. Yu \emph{et~al.}, ``{Orca: A Distributed Serving System for Transformer-Based Generative Models},'' in \emph{OSDI}, 2022.

\bibitem{sandisk2025hbf}
\BIBentryALTinterwordspacing
{SanDisk}, ``{Memory-Centric {AI}: {SanDisk}'s High Bandwidth Flash Will Redefine {AI} Infrastructure},'' 2025. [Online]. Available: \url{https://www.sandisk.com/company/newsroom/blogs/2025/memory-centric-AI-sandisks-high-bandwidth-flash-will-redefine-ai-infrastructure}
\BIBentrySTDinterwordspacing

\bibitem{ha2026h3}
M.~Ha \emph{et~al.}, ``{{H$^3$}: Hybrid Architecture Using High Bandwidth Memory and High Bandwidth Flash for Cost-Efficient {LLM} Inference},'' \emph{CAL}, 2026.

\bibitem{suh2026hbfworkload}
H.~S. Suh, ``{Design of GPU-HBM-HBF Architecture for Long Context Large Language Model Inference Considering Workload and Signal/Power Integrity},'' Presentation, TeraByte Interconnection and Package Laboratory, KAIST, 2026.

\bibitem{kim2026hbfroadmap}
J.~Kim, ``{HBF Technology, Workload Analysis and Roadmap},'' Presentation, TeraByte Interconnection and Package Laboratory, KAIST, 2026.

\bibitem{hsu2026haven}
P.-K. Hsu \emph{et~al.}, ``{HAVEN: High-Bandwidth Flash Augmented Vector Engine for Large-Scale Approximate Nearest-Neighbor Search Acceleration},'' arXiv:2603.01175 [cs.AR], 2026.

\bibitem{sun2025lincoln}
W.~Sun \emph{et~al.}, ``{Lincoln: Real-Time 50$\sim$100B LLM Inference on Consumer Devices with LPDDR-Interfaced, Compute-Enabled Flash Memory},'' in \emph{HPCA}, 2025.

\bibitem{wu2026memexplorer}
H.~Wu \emph{et~al.}, ``{MemExplorer: Navigating the Heterogeneous Memory Design Space for Agentic Inference NPUs},'' arXiv:2604.16007 [cs.AR], 2026.

\bibitem{sandisk2025hbffactsheet}
\BIBentryALTinterwordspacing
{SanDisk}, ``{High Bandwidth Flash: Tech Brief},'' Jul. 2025. [Online]. Available: \url{https://documents.sandisk.com/content/dam/asset-library/en_us/assets/public/sandisk/collateral/company/Sandisk-HBF-Fact-Sheet.pdf}
\BIBentrySTDinterwordspacing

\bibitem{son2026exploring}
D.~Son \emph{et~al.}, ``{Exploring High-Bandwidth Flash for Modern LLM Inference: Opportunities and Challenges},'' \emph{CAL}, 2026.

\bibitem{oliveira2026flintcal}
G.~F. Oliveira \emph{et~al.}, ``{FLINT: Efficiently Exploiting High-Bandwidth Flash for Capacity-Scalable LLM Inference Acceleration},'' \emph{CAL}, 2026.

\bibitem{oliveira2026flintarxiv}
G.~F. Oliveira \emph{et~al.}, ``{FLINT: Efficiently Leveraging High Bandwidth Flash for Capacity-Scalable LLM Inference Acceleration},'' arXiv:2608.25062 [cs.AR], 2026.

\bibitem{flint2027hpca}
G.~F. Oliveira \emph{et~al.}, ``{{FLINT}: Efficiently Leveraging High Bandwidth Flash for Capacity-Scalable {LLM} Inference Acceleration},'' in \emph{HPCA}, 2027, (to appear).

\bibitem{kyung2026kvhbf}
K.~Kyung \emph{et~al.}, ``{High-Bandwidth Flash for {KV} Caches: Endurance and Performance Implications},'' \emph{CAL}, 2026.

\bibitem{park2026cbd}
J.~Park \emph{et~al.}, ``{{HBM-HBF}-Centric Memory Pooling Architecture with Custom Base Die for Terabyte-Scale {LLM} Inference},'' \emph{CAL}, 2026.

\bibitem{flashaccel2026}
X.~Wang \emph{et~al.}, ``{{FlashAccel}: Leveraging High-Bandwidth Flash ({HBF}) for High-Throughput {LLM} Inference},'' arXiv:2607.10186 [cs.AR], 2026.

\bibitem{kim2014hbm}
J.~Kim and Y.~Kim, ``{HBM: Memory Solution for Bandwidth-Hungry Processors},'' in \emph{HCS}, 2014.

\bibitem{jedec2022hbm3}
{JEDEC}, ``{{High Bandwidth Memory (HBM) DRAM} Standard},'' 2022.

\bibitem{lee2016simultaneous}
D.~Lee \emph{et~al.}, ``{Simultaneous Multi-Layer Access: Improving 3D-Stacked Memory Bandwidth at Low Cost},'' \emph{ACM TACO}, 2016.

\bibitem{xue2024moeinfinity}
L.~Xue \emph{et~al.}, ``{{MoE-Infinity}: Efficient {MoE} Inference on Personal Machines with Sparsity-Aware Expert Cache},'' arXiv:2401.14361 [cs.LG], 2024.

\bibitem{li2023lina}
J.~Li \emph{et~al.}, ``{Accelerating Distributed MoE Training and Inference with Lina},'' in \emph{ATC}, 2023.

\bibitem{kong2024swapmoe}
R.~Kong \emph{et~al.}, ``{SwapMoE: Serving Off-the-Shelf MoE-Based Large Language Models with Tunable Memory Budget},'' in \emph{ACL}, 2024.

\bibitem{fang2025klotski}
Z.~Fang \emph{et~al.}, ``{Klotski: Efficient Mixture-of-Expert Inference via Expert-Aware Multi-Batch Pipeline},'' in \emph{ASPLOS}, 2025.

\bibitem{yi2025edgemoe}
R.~Yi \emph{et~al.}, ``{EdgeMoE: Empowering Sparse Large Language Models on Mobile Devices},'' \emph{TMC}, 2025.

\bibitem{kong2025pcmoe}
R.~Kong \emph{et~al.}, ``{Serving MoE Models on Resource-Constrained Edge Devices via Dynamic Expert Swapping},'' \emph{TC}, 2025.

\bibitem{finemoe2026}
H.~Yu \emph{et~al.}, ``{Taming Latency-Memory Trade-Off in {MoE}-Based {LLM} Serving via Fine-Grained Expert Offloading},'' in \emph{EuroSys}, 2026.

\bibitem{patterns2026isca}
Z.~Yu \emph{et~al.}, ``{Patterns Behind Chaos: Forecasting Data Movement for Efficient Large-Scale {MoE} {LLM} Inference},'' in \emph{ISCA}, 2026.

\bibitem{liu2026step}
F.~Liu \emph{et~al.}, ``{STEP: Adaptive Spatio-Temporal Expert Prefetching for Low-Latency and Memory-Efficient MoE Inference},'' in \emph{ISCA}, 2026.

\bibitem{mu2026domoe}
Y.~Mu \emph{et~al.}, ``{DoMoE: Domain-Aware Semantic Expert Prediction for Efficient MoE Inference Under Expert Offloading},'' in \emph{IJCAI}, 2026.

\bibitem{kim2026adept}
H.~Kim \emph{et~al.}, ``{Two-Stage Expert Offloading for Domain-Aware MoE Inference},'' \emph{IEEE Access}, 2026.

\bibitem{zhang2026saem}
Y.~Zhang \emph{et~al.}, ``{SAEM: Stage-Aware Expert Management for Memory-Efficient MoE Inference in Chain-of-Thought Reasoning},'' in \emph{DAC}, 2026.

\bibitem{choi2026slicemoe}
Y.~Choi \emph{et~al.}, ``{SliceMoE: Bit-Sliced Expert Caching under Miss-Rate Constraints for Efficient MoE Inference},'' in \emph{DAC}, 2026.

\bibitem{han2026migmoe}
X.~Han \emph{et~al.}, ``{MigMoE: Task-Aware Expert Migration for Faster and More Balanced Expert-Parallel MoE Inference},'' in \emph{ICPP}, 2026.

\bibitem{du2024sida}
Z.~Du \emph{et~al.}, ``{SiDA-MoE: Sparsity-Inspired Data-Aware Serving for Efficient and Scalable Large Mixture-of-Experts Models},'' in \emph{MLSys}, 2024.

\bibitem{song2024promoe}
X.~Song \emph{et~al.}, ``{{ProMoE}: Fast {MoE}-Based {LLM} Serving using Proactive Caching},'' arXiv:2410.22134 [cs.DC], 2024.

\bibitem{zhou2025floe}
Y.~Zhou \emph{et~al.}, ``{FloE: On-the-Fly MoE Inference on Memory-Constrained GPU},'' in \emph{ICML}, 2025.

\bibitem{he2026expertflow}
X.~He \emph{et~al.}, ``{ExpertFlow: Efficient Mixture-of-Experts Inference via Predictive Expert Caching and Token Scheduling},'' in \emph{DAC}, 2026.

\bibitem{wang2027specter}
W.~Wang \emph{et~al.}, ``{Specter: Fast MoE Inference via Quantization-Enabled Multi-Step Speculative Offloading},'' in \emph{ASPLOS}, 2027.

\bibitem{yu2026layerscope}
E.~Yu \emph{et~al.}, ``{LayerScope: Predictive Cross-Layer Scheduling for Efficient Multi-Batch MoE Inference on Legacy Servers},'' in \emph{ICS}, 2026.

\bibitem{zhao2026mobile}
Y.~Zhao \emph{et~al.}, ``{MoBiLE: Efficient Mixture-of-Experts Inference on Consumer GPU with Mixture of Big Little Experts},'' in \emph{ASP-DAC}, 2026.

\bibitem{zheng2026ssmoe}
P.~Zheng \emph{et~al.}, ``{Self-Speculative Decoding for On-Device MoE Acceleration},'' in \emph{WWW}, 2026.

\bibitem{wang2026casmoe}
C.~Wang \emph{et~al.}, ``{CasMoE: A Cascaded Framework for Efficient MoE Inference on Resource-Constrained Devices},'' in \emph{AAAI}, 2026.

\bibitem{li2026commitmoe}
H.~Li \emph{et~al.}, ``{CommitMoE: Efficient Fallback-Free MoE Inference with Offloading Under GPU Memory Constraints},'' in \emph{AAAI}, 2026.

\bibitem{director2026}
Q.~Liu \emph{et~al.}, ``{{Director}: Accelerating Distributed {MoE} Serving via Online Proactive Expert Placement},'' in \emph{INFOCOM}, 2026.

\bibitem{hwang2024pregated}
R.~Hwang \emph{et~al.}, ``{Pre-Gated {MoE}: An Algorithm-System Co-Design for Fast and Scalable Mixture-of-Expert Inference},'' in \emph{ISCA}, 2024.

\bibitem{cai2024readme}
R.~Cai \emph{et~al.}, ``{{Read-ME}: Refactorizing {LLMs} as Router-Decoupled Mixture of Experts with System Co-Design},'' in \emph{NeurIPS}, 2024.

\bibitem{eliseev2023mixtraloffload}
A.~Eliseev and D.~Mazur, ``{Fast Inference of Mixture-of-Experts Language Models with Offloading},'' arXiv:2312.17238 [cs.LG], 2023.

\bibitem{zhang2025daop}
Y.~Zhang \emph{et~al.}, ``{DAOP: Data-Aware Offloading and Predictive Pre-Calculation for Efficient MoE Inference},'' in \emph{DATE}, 2025.

\bibitem{fang2025fate}
Z.~Fang \emph{et~al.}, ``{Fate: Fast Edge Inference of Mixture-of-Experts Models via Cross-Layer Gate},'' in \emph{WWW}, 2026.

\bibitem{zhong2024adapmoe}
S.~Zhong \emph{et~al.}, ``{{AdapMoE}: Adaptive Sensitivity-Based Expert Gating and Management for Efficient {MoE} Inference},'' in \emph{ICCAD}, 2024.

\bibitem{tang2024hobbit}
P.~Tang \emph{et~al.}, ``{MoE-APEX: An Efficient MoE Inference System with Adaptive Precision Expert Offloading},'' in \emph{ASPLOS}, 2026.

\bibitem{zhong2025hybrimoe}
S.~Zhong \emph{et~al.}, ``{HybriMoE: Hybrid CPU-GPU Scheduling and Cache Management for Efficient MoE Inference},'' in \emph{DAC}, 2025.

\bibitem{mutlu2004cache}
O.~Mutlu \emph{et~al.}, ``{Cache Filtering Techniques to Reduce the Negative Impact of Useless Speculative Memory References on Processor Performance},'' in \emph{SBAC-PAD}, 2004.

\bibitem{srinath2007fdp}
S.~Srinath \emph{et~al.}, ``{Feedback Directed Prefetching: Improving the Performance and Bandwidth-Efficiency of Hardware Prefetchers},'' in \emph{HPCA}, 2007.

\bibitem{patel2024splitwise}
P.~Patel \emph{et~al.}, ``{{Splitwise}: Efficient Generative {LLM} Inference Using Phase Splitting},'' in \emph{ISCA}, 2024.

\bibitem{zhong2024distserve}
Y.~Zhong \emph{et~al.}, ``{DistServe: Disaggregating Prefill and Decoding for Goodput-Optimized Large Language Model Serving},'' in \emph{OSDI}, 2024.

\bibitem{agrawal2024sarathi}
A.~Agrawal \emph{et~al.}, ``{Taming Throughput-Latency Tradeoff in LLM Inference with Sarathi-Serve},'' in \emph{OSDI}, 2024.

\bibitem{zhou2024survey}
Z.~Zhou \emph{et~al.}, ``{A Survey on Efficient Inference for Large Language Models},'' arXiv:2404.14294 [cs.CL], 2024.

\bibitem{jiang2024mixtral}
A.~Q. Jiang \emph{et~al.}, ``{Mixtral of Experts},'' arXiv:2401.04088 [cs.LG], 2024.

\bibitem{liu2026earth}
F.~Liu \emph{et~al.}, ``{EARTH: An Efficient MoE Accelerator with Entropy-Aware Speculative Prefetch and Result Reuse},'' in \emph{ASPLOS}, 2026.

\bibitem{li2025diffmoe}
K.~Li \emph{et~al.}, ``{Diff-MoE: Efficient Batched MoE Inference with Priority-Driven Differential Expert Caching},'' in \emph{SC}, 2025.

\bibitem{chen2026firmmoe}
K.~Chen \emph{et~al.}, ``{FIRM-MoE: Fine-Grained Expert Decomposition for Resource-Adaptive MoE Inference},'' in \emph{AAAI}, 2026.

\bibitem{lin2026moebalance}
T.~Lin \emph{et~al.}, ``{MoE-Balance: Unleashing the Full Potential of CPU-GPU Heterogeneity for Efficient MoE Inference},'' in \emph{DAC}, 2026.

\bibitem{zhang2026smoeipdps}
R.~Zhang \emph{et~al.}, ``{Efficient MoE Inference on Single Consumer-grade GPU with Dynamic Expert Caching},'' in \emph{IPDPS}, 2026.

\bibitem{li2026weaver}
H.~Li \emph{et~al.}, ``{Weaver: Stratified Expert Scheduling for Memory-Constrained MoE Inference},'' in \emph{DAC}, 2026.

\bibitem{han2026predmoe}
W.~Han \emph{et~al.}, ``{POSTER: Prediction-Enhanced Expert Prefetching and Eviction for MoE Offloading via PRED-MoE},'' in \emph{SIGCOMM}, 2026.

\bibitem{chen2026libre}
K.-Y. Chen and J.~Chou, ``{LIBRE: Lookahead I/O-Efficient Buffered REbatching for MoE Serving},'' in \emph{CLUSTER}, 2026.

\bibitem{huang2024towardmoe}
H.~Huang \emph{et~al.}, ``{Toward Efficient Inference for Mixture of Experts},'' in \emph{NeurIPS}, 2024.

\bibitem{kim2024monde}
T.~Kim \emph{et~al.}, ``{{MoNDE}: Mixture of Near-Data Experts for Large-Scale Sparse Models},'' in \emph{DAC}, 2024.

\bibitem{kamahori2025fiddler}
K.~Kamahori \emph{et~al.}, ``{{Fiddler}: {CPU-GPU} Orchestration for Fast Inference of Mixture-of-Experts Models},'' in \emph{ICLR}, 2025.

\bibitem{cao2025moelightning}
S.~Cao \emph{et~al.}, ``{MoE-Lightning: High-Throughput MoE Inference on Memory-Constrained GPUs},'' in \emph{ASPLOS}, 2025.

\bibitem{chen2025ktransformers}
H.~Chen \emph{et~al.}, ``{{KTransformers}: Unleashing the Full Potential of {CPU/GPU} Hybrid Inference for {MoE} Models},'' in \emph{SOSP}, 2025.

\bibitem{wang2025d2moe}
H.~Wang \emph{et~al.}, ``{D$^2$MoE: Dual Routing and Dynamic Scheduling for Efficient On-Device MoE-Based LLM Serving},'' in \emph{MobiCom}, 2025.

\bibitem{angelopoulos2025layeredpaging}
S.~Angelopoulos \emph{et~al.}, ``{Cache Management for Mixture-of-Experts LLMs},'' in \emph{Euro-Par}, 2025.

\bibitem{skliar2025cacheconditional}
A.~Skliar \emph{et~al.}, ``{Mixture of Cache-Conditional Experts for Efficient Mobile Device Inference},'' arXiv:2412.00099 [cs.LG], 2024.

\bibitem{ssdoffloading2025harmful}
K.~Kyung \emph{et~al.}, ``{{SSD} Offloading for {LLM} Mixture-of-Experts Weights Considered Harmful in Energy Efficiency},'' \emph{CAL}, 2025.

\bibitem{liang2026notall}
J.~Liang \emph{et~al.}, ``{Not All Models Suit Expert Offloading: On Local Routing Consistency of Mixture-of-Expert Models},'' in \emph{ICLR}, 2026.

\bibitem{zhu2026smoe}
G.~Zhu \emph{et~al.}, ``{SMoE: An Algorithm-System Co-Design for Pushing MoE to the Edge via Expert Substitution},'' in \emph{ISCA}, 2026.

\bibitem{doucet2026harmoeny}
Z.~Doucet \emph{et~al.}, ``{HarMoEny: Efficient Inference of MoE Models},'' in \emph{IPDPS}, 2026.

\bibitem{yuan2026moelens}
Y.~Yuan \emph{et~al.}, ``{MoE-Lens: Towards the Hardware Limit of High-Throughput MoE LLM Serving Under Resource Constraints},'' in \emph{HPDC}, 2026.

\bibitem{huang2026cpugpu}
E.-M. Huang \emph{et~al.}, ``{Efficient CPU-GPU Collaborative Inference for MoE-Based LLMs on Memory-Limited Systems},'' in \emph{ASP-DAC}, 2026.

\bibitem{pan2026trimoe}
Y.~Pan \emph{et~al.}, ``{TriMoE: Augmenting GPU with AMX-Enabled CPU and DIMM-NDP for High-Throughput MoE Inference via Offloading},'' in \emph{DAC}, 2026.

\bibitem{luo2026lightmoe}
P.~Luo \emph{et~al.}, ``{LightMoE: Task-Aware Expert Availability Management for Memory-Efficient MoE-LLM Inference},'' in \emph{Findings of ACL}, 2026.

\bibitem{chen2026slimcaching}
Q.~Chen \emph{et~al.}, ``{SlimCaching: Edge Caching of Mixture-of-Experts for Distributed Inference},'' \emph{TMC}, 2026.

\bibitem{bez2003introduction}
R.~Bez \emph{et~al.}, ``{Introduction to Flash Memory},'' \emph{Proc. IEEE}, 2003.

\bibitem{nadig2023venice}
R.~Nadig \emph{et~al.}, ``{Venice: Improving Solid-State Drive Parallelism at Low Cost via Conflict-Free Accesses},'' in \emph{ISCA}, 2023.

\bibitem{tavakkol2018mqsim}
A.~Tavakkol \emph{et~al.}, ``{MQSim: A Framework for Enabling Realistic Studies of Modern Multi-Queue SSD Devices},'' in \emph{FAST}, 2018.

\bibitem{dirik2009performance}
C.~Dirik and B.~Jacob, ``{The Performance of PC Solid-State Disks (SSDs) as a Function of Bandwidth, Concurrency, Device Architecture, and System Organization},'' in \emph{ISCA}, 2009.

\bibitem{tavakkol2014design}
A.~Tavakkol \emph{et~al.}, ``{Design for Scalability in Enterprise SSDs},'' in \emph{PACT}, 2014.

\bibitem{eshghi2018ssd}
K.~Eshghi and R.~Micheloni, ``{SSD Architecture and PCI Express Interface},'' in \emph{Inside Solid State Drives (SSDs)}.\hskip 1em plus 0.5em minus 0.4em\relax Springer, 2012.

\bibitem{hu2013exploring}
Y.~Hu \emph{et~al.}, ``{Exploring and Exploiting the Multilevel Parallelism Inside SSDs for Improved Performance and Endurance},'' \emph{TC}, 2012.

\bibitem{cho2015design}
S.~Cho \emph{et~al.}, ``{Design Tradeoffs of SSDs: From Energy Consumption’s Perspective},'' \emph{TOS}, 2015.

\bibitem{gao2014exploiting}
C.~Gao \emph{et~al.}, ``{Exploiting Parallelism in I/O Scheduling for Access Conflict Minimization in Flash-Based Solid State Drives},'' in \emph{MSST}, 2014.

\bibitem{gao2018exploiting}
C.~Gao \emph{et~al.}, ``{Exploiting Parallelism for Access Conflict Minimization in Flash-Based Solid State Drives},'' \emph{TCAD}, 2017.

\bibitem{tavakkol2016performance}
A.~Tavakkol \emph{et~al.}, ``{Performance Evaluation of Dynamic Page Allocation Strategies in SSDs},'' \emph{TOMPECS}, 2016.

\bibitem{kim2022networked}
J.~Kim \emph{et~al.}, ``{Networked SSD: Flash Memory Interconnection Network for High-Bandwidth SSD},'' in \emph{MICRO}, 2022.

\bibitem{lee2022mqsim}
D.~Lee \emph{et~al.}, ``{MQSim-E: An Enterprise SSD Simulator},'' \emph{CAL}, 2022.

\bibitem{jung2014sprinkler}
M.~Jung and M.~T. Kandemir, ``{Sprinkler: Maximizing Resource Utilization in Many-Chip Solid State Disks},'' in \emph{HPCA}, 2014.

\bibitem{chen2011essential}
F.~Chen \emph{et~al.}, ``{Essential Roles of Exploiting Internal Parallelism of Flash Memory Based Solid State Drives in High-Speed Data Processing},'' in \emph{HPCA}, 2011.

\bibitem{sharma2024universal}
D.~D. Sharma and T.~Coughlin, ``{Universal Chiplet Interconnect Express: An Open Industry Standard for Memory and Storage Applications},'' \emph{Computer}, 2024.

\bibitem{cai2017nand}
Y.~Cai \emph{et~al.}, ``{Error Characterization, Mitigation, and Recovery in Flash-Memory-Based Solid-State Drives},'' \emph{Proc. IEEE}, 2017.

\bibitem{cai2018reliability}
Y.~Cai \emph{et~al.}, ``{Reliability Issues in Flash-Memory-Based Solid-State Drives: Experimental Analysis, Mitigation, Recovery},'' in \emph{{Inside Solid State Drives (SSDs)}}.\hskip 1em plus 0.5em minus 0.4em\relax Springer, 2018.

\bibitem{micheloni2010inside}
R.~Micheloni \emph{et~al.}, \emph{{Inside NAND Flash Memories}}.\hskip 1em plus 0.5em minus 0.4em\relax Springer Science \& Business Media, 2010.

\bibitem{micheloni2018inside}
R.~Micheloni \emph{et~al.}, \emph{{Inside Solid State Drives (SSDs)}}, 2018.

\bibitem{kim20221tb}
M.~Kim \emph{et~al.}, ``{A 1Tb 3b/Cell 8th-Generation 3D-NAND Flash Memory with 164MB/s Write Throughput and a 2.4Gb/s Interface},'' in \emph{ISSCC}, 2022.

\bibitem{cho2022tb}
W.~Cho \emph{et~al.}, ``{A 1-Tb, 4b/Cell, 176-Stacked-WL 3D-NAND Flash Memory with Improved Read Latency and a 14.8Gb/mm2 Density},'' in \emph{ISSCC}, 2022.

\bibitem{kouchi2021128gb}
T.~Kouchi \emph{et~al.}, ``{A 128Gb 1-bit/Cell 96-Word-Line-Layer 3D Flash Memory to Improve the Random Read Latency with {$t_\mathrm{Prog}$} = 75~{$\mu$}s and {$t_\mathrm{R}$} = 4~{$\mu$}s},'' \emph{JSSC}, 2020.

\bibitem{yuh2022tb}
J.~Yuh \emph{et~al.}, ``{A 1-Tb 4b/Cell 4-Plane 162-Layer 3D Flash Memory with a 2.4-Gb/s I/O Speed Interface},'' in \emph{ISSCC}, 2022.

\bibitem{kim2023high}
B.~Kim \emph{et~al.}, ``{A High-Performance 1Tb 3b/Cell 3D-NAND Flash with a 194MB/s Write Throughput on over 300 Layers},'' in \emph{ISSCC}, 2023.

\bibitem{shiozawa2020emerging}
T.~Shiozawa \emph{et~al.}, ``{Emerging Usage and Evaluation of Low Latency FLASH},'' in \emph{IMW}, 2020.

\bibitem{cheong2018flash}
W.~Cheong \emph{et~al.}, ``{A Flash Memory Controller for 15$\mu$s Ultra-Low-Latency SSD Using High-Speed 3D NAND Flash with 3$\mu$s Read Time},'' in \emph{ISSCC}, 2018.

\bibitem{mansouri2022genstore}
N.~Mansouri~Ghiasi \emph{et~al.}, ``{GenStore: A High-Performance In-Storage Processing System for Genome Sequence Analysis},'' in \emph{ASPLOS}, 2022.

\bibitem{cho2024aero}
S.~Cho \emph{et~al.}, ``{AERO: Adaptive Erase Operation for Improving Lifetime and Performance of Modern NAND Flash-Based SSDs},'' in \emph{ASPLOS}, 2024.

\bibitem{park2022flash}
J.~Park \emph{et~al.}, ``{Flash-Cosmos: In-Flash Bulk Bitwise Operations Using Inherent Computation Capability of NAND Flash Memory},'' in \emph{MICRO}, 2022.

\bibitem{hu2011performance}
Y.~Hu \emph{et~al.}, ``{Performance Impact and Interplay of SSD Parallelism through Advanced Commands, Allocation Strategy and Data Granularity},'' in \emph{SC}, 2011.

\bibitem{mao2018improving}
B.~Mao \emph{et~al.}, ``{Improving the SSD Performance by Exploiting Request Characteristics and Internal Parallelism},'' \emph{TCAD}, 2017.

\bibitem{yuzuguler2025preserve}
A.~C. Y{\"u}z{\"u}g{\"u}ler \emph{et~al.}, ``{PRESERVE: Prefetching Model Weights and KV-Cache in Distributed LLM Serving},'' arXiv:2501.08192 [cs.AI], 2025.

\bibitem{higuchi20211tb}
T.~Higuchi \emph{et~al.}, ``{A 1Tb 3b/Cell 3D-Flash Memory in a 170+ Word-Line-Layer Technology},'' in \emph{ISSCC}, 2021.

\bibitem{khakifirooz20211tb}
A.~Khakifirooz \emph{et~al.}, ``{A 1Tb 4b/Cell 144-Tier Floating-Gate 3D-NAND Flash Memory with 40MB/s Program Throughput and 13.8Gb/mm2 Bit Density},'' in \emph{ISSCC}, 2021.

\bibitem{cai2017vulnerabilities}
Y.~Cai \emph{et~al.}, ``{Vulnerabilities in MLC NAND Flash Memory Programming: Experimental Analysis, Exploits, and Mitigation Techniques},'' in \emph{HPCA}, 2017.

\bibitem{park2021reducing}
J.~Park \emph{et~al.}, ``{Reducing Solid-State Drive Read Latency by Optimizing Read-Retry},'' in \emph{ASPLOS}, 2021.

\bibitem{cai2012error}
Y.~Cai \emph{et~al.}, ``{Error Patterns in MLC NAND Flash Memory: Measurement, Characterization, and Analysis},'' in \emph{DATE}, 2012.

\bibitem{grupp2009characterizing}
L.~M. Grupp \emph{et~al.}, ``{Characterizing Flash Memory: Anomalies, Observations, and Applications},'' in \emph{MICRO}, 2009.

\bibitem{mielke2008bit}
N.~Mielke \emph{et~al.}, ``{Bit Error Rate in NAND Flash Memories},'' in \emph{IRPS}, 2008.

\bibitem{papandreou2014adaptive}
N.~Papandreou \emph{et~al.}, ``{Using Adaptive Read Voltage Thresholds to Enhance the Reliability of MLC NAND Flash Memory Systems},'' in \emph{GLSVLSI}, 2014.

\bibitem{takeuchi1999negative}
K.~Takeuchi \emph{et~al.}, ``{A Negative Vth Cell Architecture for Highly Scalable, Excellently Noise-Immune, and Highly Reliable NAND Flash Memories},'' in \emph{VLSI Symp.}, 1999.

\bibitem{ha2013read}
K.~Ha \emph{et~al.}, ``{A Read-Disturb Management Technique for High-Density NAND Flash Memory},'' in \emph{APSys}, 2013.

\bibitem{papandreou2016effect}
N.~Papandreou \emph{et~al.}, ``{Effect of Read Disturb on Incomplete Blocks in MLC NAND Flash Arrays},'' in \emph{IMW}, 2016.

\bibitem{ha2016integrated}
K.~Ha \emph{et~al.}, ``{An Integrated Approach for Managing Read Disturbs in High-Density NAND Flash Memory},'' \emph{TCAD}, 2015.

\bibitem{cooke2007nand}
J.~Cooke, ``{The Inconvenient Truths About {NAND} Flash Memory},'' in \emph{MEMCON}, 2007.

\bibitem{parnell2014modelling}
T.~Parnell \emph{et~al.}, ``{Modelling of the Threshold Voltage Distributions of Sub-20nm NAND Flash Memory},'' in \emph{GLOBECOM}, 2014.

\bibitem{cai2013error}
Y.~Cai \emph{et~al.}, ``{Error Analysis and Retention-Aware Error Management for NAND Flash Memory},'' \emph{Intel Technology Journal}, 2013.

\bibitem{ren2023read}
T.~Ren \emph{et~al.}, ``{Read Disturb and Reliability: The Complete Story for 3D CT NAND Flash},'' in \emph{NVMSA}, 2023.

\bibitem{zambelli2017uniform}
C.~Zambelli \emph{et~al.}, ``{Uniform and Concentrated Read Disturb Effects in Mid-1X TLC NAND Flash Memories for Enterprise Solid State Drives},'' in \emph{IRPS}, 2017.

\bibitem{li2020mitigating}
J.~Li \emph{et~al.}, ``{Mitigating Negative Impacts of Read Disturb in SSDs},'' \emph{TODAES}, 2020.

\bibitem{liao2022read}
J.~Liao \emph{et~al.}, ``{Read Refresh Scheduling and Data Reallocation against Read Disturb in SSDs},'' \emph{TECS}, 2022.

\bibitem{yang2024comprehensive}
S.~Yang \emph{et~al.}, ``{Comprehensive Characterizations on Read Disturbs in QLC Charge-Trap (CT) 3D NAND Flash},'' in \emph{ICSICT}, 2024.

\bibitem{cai2015read}
Y.~Cai \emph{et~al.}, ``{Read Disturb Errors in MLC NAND Flash Memory: Characterization, Mitigation, and Recovery},'' in \emph{DSN}, 2015.

\bibitem{park2026readdisturbssd}
Y.~Park \emph{et~al.}, ``{Experimental Study on System-Level Performance Impact of Read Disturbance in Modern SSDs},'' in \emph{SIGMETRICS}, 2026.

\bibitem{cai2012flash}
Y.~Cai \emph{et~al.}, ``{Flash Correct-and-Refresh: Retention-Aware Error Management for Increased Flash Memory Lifetime},'' in \emph{ICCD}, 2012.

\bibitem{pan2012quasi}
Y.~Pan \emph{et~al.}, ``{Quasi-Nonvolatile SSD: Trading Flash Memory Nonvolatility to Improve Storage System Performance for Enterprise Applications},'' in \emph{HPCA}, 2012.

\bibitem{liu2013duracache}
R.-S. Liu \emph{et~al.}, ``{DuraCache: A Durable SSD Cache Using MLC NAND Flash},'' in \emph{DAC}, 2013.

\bibitem{luo2015warm}
Y.~Luo \emph{et~al.}, ``{WARM: Improving NAND Flash Memory Lifetime with Write-hotness Aware Retention Management},'' in \emph{MSST}, 2015.

\bibitem{luo2018heatwatch}
Y.~Luo \emph{et~al.}, ``{HeatWatch: Improving 3D NAND Flash Memory Device Reliability by Exploiting Self-Recovery and Temperature-Awareness},'' in \emph{HPCA}, 2018.

\bibitem{luo2018improving}
Y.~Luo \emph{et~al.}, ``{Improving 3D NAND Flash Memory Lifetime by Tolerating Early Retention Loss and Process Variation},'' in \emph{SIGMETRICS}, 2018.

\bibitem{chun2025straw}
M.~Chun \emph{et~al.}, ``{STRAW: A Stress-Aware WL-Based Read Reclaim Technique for High-Density NAND Flash-Based SSDs},'' \emph{CAL}, 2024.

\bibitem{lee2025dear}
J.~Lee \emph{et~al.}, ``{DEAR: Improving Performance and Lifetime of SSDs Using Dynamic Error-Aware Refresh},'' in \emph{MICRO}, 2025.

\bibitem{zhang2023cocktail}
G.~Zhang \emph{et~al.}, ``{Cocktail: Mixing Data with Different Characteristics to Reduce Read Reclaims for NAND Flash Memory},'' \emph{TCAD}, 2022.

\bibitem{koh2009nand}
Y.~Koh, ``{NAND Flash Scaling Beyond 20nm},'' in \emph{IMW}, 2009.

\bibitem{sun2016exploring}
H.~Sun \emph{et~al.}, ``{Exploring SSD Endurance Model Based on Write Amplification and Temperature},'' in \emph{IGSC}, 2016.

\bibitem{tan2015cost}
S.~Tan \emph{et~al.}, ``{Cost-Effectively Improving Life Endurance of MLC NAND Flash SSDs via Hierarchical Data Redundancy and Heterogeneous Flash Memory},'' in \emph{NAS}, 2015.

\bibitem{chang2004real}
L.-P. Chang \emph{et~al.}, ``{Real-Time Garbage Collection for Flash-Memory Storage Systems of Real-Time Embedded Systems},'' \emph{TECS}, 2004.

\bibitem{yang2014garbage}
M.-C. Yang \emph{et~al.}, ``{Garbage Collection and Wear Leveling for Flash Memory: Past and Future},'' in \emph{SMARTCOMP}, 2014.

\bibitem{gal2005algorithms}
E.~Gal and S.~Toledo, ``{Algorithms and Data Structures for Flash Memories},'' \emph{CSUR}, 2005.

\bibitem{chang2007efficient}
L.-P. Chang, ``{On Efficient Wear Leveling for Large-Scale Flash-Memory Storage Systems},'' in \emph{SAC}, 2007.

\bibitem{lim2010faster}
S.-P. Lim \emph{et~al.}, ``{FASTer FTL for Enterprise-Class Flash Memory SSDs},'' in \emph{SNAPI}, 2010.

\bibitem{zhou2015efficient}
Y.~Zhou \emph{et~al.}, ``{An Efficient Page-Level FTL to Optimize Address Translation in Flash Memory},'' in \emph{EuroSys}, 2015.

\bibitem{shin2009ftl}
J.-Y. Shin \emph{et~al.}, ``{FTL Design Exploration in Reconfigurable High-Performance SSD for Server Applications},'' in \emph{SC}, 2009.

\bibitem{murugan2011rejuvenator}
M.~Murugan and D.~Du, ``{Rejuvenator: A Static Wear Leveling Algorithm for NAND Flash Memory with Minimized Overhead},'' in \emph{MSST}, 2011.

\bibitem{dharamjeet2022llsm}
Dharamjeet \emph{et~al.}, ``{LLSM: A Lifetime-Aware Wear-Leveling for LSM-Tree on NAND Flash Memory},'' \emph{TCAD}, 2022.

\bibitem{li2019pattern}
J.~Li \emph{et~al.}, ``{Pattern-Based Write Scheduling and Read Balance-Oriented Wear-Leveling for Solid State Drivers},'' in \emph{MSST}, 2019.

\bibitem{qureshi2007adaptive}
M.~K. Qureshi \emph{et~al.}, ``{Adaptive Insertion Policies for High Performance Caching},'' in \emph{ISCA}, 2007.

\bibitem{jaleel2008adaptive}
A.~Jaleel \emph{et~al.}, ``{Adaptive Insertion Policies for Managing Shared Caches},'' in \emph{PACT}, 2008.

\bibitem{jaleel2010high}
A.~Jaleel \emph{et~al.}, ``{High Performance Cache Replacement Using Re-Reference Interval Prediction (RRIP)},'' in \emph{ISCA}, 2010.

\bibitem{seshadri2012evicted}
V.~Seshadri \emph{et~al.}, ``{The Evicted-Address Filter: A Unified Mechanism to Address Both Cache Pollution and Thrashing},'' in \emph{PACT}, 2012.

\bibitem{seshadri2015mitigating}
V.~Seshadri \emph{et~al.}, ``{Mitigating Prefetcher-Caused Pollution using Informed Caching Policies for Prefetched Blocks},'' \emph{TACO}, 2015.

\bibitem{lee2010dramaware}
C.~J. Lee \emph{et~al.}, ``{{DRAM}-Aware Last-Level Cache Writeback: Reducing Write-Caused Interference in Memory Systems},'' The University of Texas at Austin, High Performance Systems Group, Tech. Rep. TR-HPS-2010-002, 2010.

\bibitem{stuecheli2010virtual}
J.~Stuecheli \emph{et~al.}, ``{The Virtual Write Queue: Coordinating DRAM and Last-Level Cache Policies},'' in \emph{ISCA}, 2010.

\bibitem{lee2000eager}
H.~Lee \emph{et~al.}, ``{Eager Writeback - A Technique for Improving Bandwidth Utilization},'' in \emph{MICRO}, 2000.

\bibitem{wang2012improving}
Z.~Wang \emph{et~al.}, ``{Improving Writeback Efficiency with Decoupled Last-Write Prediction},'' in \emph{ISCA}, 2012.

\bibitem{seshadri2014dirty}
V.~Seshadri \emph{et~al.}, ``{The Dirty-Block Index},'' in \emph{ISCA}, 2014.

\bibitem{usui2016dash}
H.~Usui \emph{et~al.}, ``{DASH: Deadline-Aware High-Performance Memory Scheduler for Heterogeneous Systems with Hardware Accelerators},'' \emph{TACO}, 2016.

\bibitem{jain2016back}
A.~Jain and C.~Lin, ``{Back to the Future: Leveraging Belady’s Algorithm for Improved Cache Replacement},'' in \emph{ISCA}, 2016.

\bibitem{jimenez2017multiperspective}
D.~A. Jim{\'e}nez and E.~Teran, ``{Multiperspective Reuse Prediction},'' in \emph{MICRO}, 2017.

\bibitem{wu2011ship}
C.-J. Wu \emph{et~al.}, ``{SHiP: Signature-Based Hit Predictor for High Performance Caching},'' in \emph{MICRO}, 2011.

\bibitem{khan2010sampling}
S.~M. Khan \emph{et~al.}, ``{Sampling Dead Block Prediction for Last-Level Caches},'' in \emph{MICRO}, 2010.

\bibitem{liu2008cache}
H.~Liu \emph{et~al.}, ``{Cache Bursts: A New Approach for Eliminating Dead Blocks and Increasing Cache Efficiency},'' in \emph{MICRO}, 2008.

\bibitem{hu2002timekeeping}
Z.~Hu \emph{et~al.}, ``{Timekeeping in the Memory System: Predicting and Optimizing Memory Behavior},'' in \emph{ISCA}, 2002.

\bibitem{wong2000modified}
W.~Wong and J.-L. Baer, ``{Modified LRU Policies for Improving Second-level Cache Behavior},'' in \emph{HPCA}, 2000.

\bibitem{piquet2007exploiting}
T.~Piquet \emph{et~al.}, ``{Exploiting Single-Usage for Effective Memory Management},'' in \emph{ACSAC}, 2007.

\bibitem{rivers1996reducing}
J.~Rivers and E.~Davidson, ``{Reducing Conflicts in Direct-Mapped Caches with a Temporality-Based Design},'' in \emph{ICPP}, 1996.

\bibitem{rivers1998utilizing}
J.~A. Rivers \emph{et~al.}, ``{Utilizing Reuse Information in Data Cache Management},'' in \emph{SC}, 1998.

\bibitem{flintsim}
{HUAWEI Computing Systems Lab}, ``{FLINT Simulator},'' \url{https://github.com/huawei-csl/flint-sim}.

\bibitem{park2024attacc}
J.~Park \emph{et~al.}, ``{AttAcc! Unleashing the Power of PIM for Batched Transformer-based Generative Model Inference},'' in \emph{ASPLOS}, 2024.

\bibitem{wseworkload}
{HUAWEI Computing Systems Lab}, ``{WSE Workload Generator},'' \url{https://github.com/huawei-csl/wse-workload-generator}.

\bibitem{hendrycks2020measuring}
D.~Hendrycks \emph{et~al.}, ``{Measuring Massive Multitask Language Understanding},'' arXiv:2009.03300 [cs.CY], 2020.

\bibitem{wunderlich2003smarts}
R.~E. Wunderlich \emph{et~al.}, ``{SMARTS: Accelerating Microarchitecture Simulation via Rigorous Statistical Sampling},'' in \emph{ISCA}, 2003.

\bibitem{sheng2023flexgen}
Y.~Sheng \emph{et~al.}, ``{FlexGen: High-Throughput Generative Inference of Large Language Models with a Single GPU},'' in \emph{ICML}, 2023.

\bibitem{evans2022grace}
J.~Evans, ``{NVIDIA Grace},'' in \emph{HC}, 2022.

\bibitem{fusco2024understanding}
L.~Fusco \emph{et~al.}, ``{Understanding Data Movement in Tightly Coupled Heterogeneous Systems: A Case Study with the Grace Hopper Superchip},'' arXiv:2408.11556 [cs.DC], 2024.

\bibitem{pcisig2019pcie5}
\BIBentryALTinterwordspacing
{PCI-SIG}, ``{PCI Express Base Specification Revision 5.0},'' 2019. [Online]. Available: \url{https://pcisig.com/pci-express-5.0-specification}
\BIBentrySTDinterwordspacing

\bibitem{neugebauer2018understanding}
R.~Neugebauer \emph{et~al.}, ``{Understanding PCIe Performance for End Host Networking},'' in \emph{SIGCOMM}, 2018.

\bibitem{cacti}
P.~Shivakumar and N.~P. Jouppi, ``{CACTI 3.0: An Integrated Cache Timing, Power, and Area Model},'' Compaq Computer Corporation, Tech. Rep. 2001/2, 2001.

\bibitem{muralimanohar2007optimizing}
N.~Muralimanohar \emph{et~al.}, ``{Optimizing NUCA Organizations and Wiring Alternatives for Large Caches with CACTI 6.0},'' in \emph{MICRO}, 2007.

\bibitem{stillmaker2017Scaling}
A.~Stillmaker and B.~Baas, ``{Scaling Equations for the Accurate Prediction of {{CMOS}} Device Performance from 180 nm to 7 nm},'' \emph{Integration}, 2017.

\bibitem{atassi2026hma}
H.~Atassi \emph{et~al.}, ``{Hardware-Managed Heterogeneous High-Bandwidth Memory and Flash in LLM Inference Systems},'' \emph{CAL}, 2026.

\bibitem{ha2026hypaic}
M.~Ha \emph{et~al.}, ``{HyPAIC: Personal AI Computer with High Bandwidth Flash for High Performance Trillion-Parameter LLM Inference},'' arXiv:2611.04144 [cs.AR], 2026.

\bibitem{saxena2027slipstream}
A.~Saxena \emph{et~al.}, ``{SlipStream: Enabling HBF for GPU Systems by Mitigating the Latency and SRAM Overheads},'' in \emph{HPCA}, 2027.

\bibitem{tavakkol2018flin}
A.~Tavakkol \emph{et~al.}, ``{FLIN: Enabling Fairness and Enhancing Performance in Modern NVMe Solid State Drives},'' in \emph{ISCA}, 2018.

\bibitem{kim2021decoupled}
J.~Kim \emph{et~al.}, ``{Decoupled SSD: Reducing Data Movement on NAND-Based Flash SSD},'' \emph{CAL}, 2021.

\bibitem{gupta2009dftl}
A.~Gupta \emph{et~al.}, ``{DFTL: A Flash Translation Layer Employing Demand-Based Selective Caching of Page-Level Address Mappings},'' in \emph{ASPLOS}, 2009.

\bibitem{jiang2011s}
S.~Jiang \emph{et~al.}, ``{S-FTL: An Efficient Address Translation for Flash Memory by Exploiting Spatial Locality},'' in \emph{MSST}, 2011.

\bibitem{sun2023leaftl}
J.~Sun \emph{et~al.}, ``{LeaFTL: A Learning-Based Flash Translation Layer for Solid-State Drives},'' in \emph{ASPLOS}, 2023.

\bibitem{xue2022softssd}
J.~Xue \emph{et~al.}, ``{SoftSSD: Software-Defined SSD Development Platform for Rapid Flash Firmware Prototyping},'' in \emph{ICCD}, 2022.

\bibitem{duoserve2025}
Y.~Zhang \emph{et~al.}, ``{{DuoServe-MoE}: Dual-Phase Expert Prefetch and Caching for {LLM} Inference {QoS} Assurance},'' arXiv:2509.07379 [cs.DC], 2025.

\bibitem{seqmoe2026}
Z.~Wang \emph{et~al.}, ``{{SeqMoE}: Toward Full-Load Performance via Predictive and Graph-Compatible {MoE} Offloading},'' arXiv:2609.12978 [cs.OS], 2026.

\bibitem{spmoe2025}
L.~Chen \emph{et~al.}, ``{{SP-MoE}: Speculative Decoding and Prefetching for Accelerating {MoE}-Based Model Inference},'' arXiv:2510.10302 [cs.DC], 2025.

\bibitem{manohar2018rla}
A.~Manohar \emph{et~al.}, ``{Preserving Read Look Ahead Data in Auxiliary Latches},'' U.S. Patent 10,025,532, Jul., 2018.

\bibitem{mathada2021readsuspend}
R.~P. Mathada \emph{et~al.}, ``{Suspending and Resuming a Read Operation for a Non-Volatile Memory},'' U.S. Patent 10,922,013, Feb., 2021.

\bibitem{deliseo2024cachectx}
G.~D'Eliseo \emph{et~al.}, ``{Cache Read Context Switching in a Memory Sub-System},'' U.S. Patent 11\,886\,346, Jan., 2024.

\bibitem{buxton2023pagebuffer}
N.~Buxton \emph{et~al.}, ``{Page Buffer Enhancements},'' U.S. Patent 11\,704\,061, Jul., 2023.

\bibitem{yun2024duplex}
S.~Yun \emph{et~al.}, ``{{Duplex}: A Device for Large Language Models with Mixture of Experts, Grouped Query Attention, and Continuous Batching},'' in \emph{MICRO}, 2024.

\bibitem{deepseek2025eplb}
{DeepSeek-AI}, ``{{EPLB}: Expert Parallelism Load Balancer},'' \url{https://github.com/deepseek-ai/EPLB}, 2025.

\end{thebibliography}
}

\end{document}